%% file: main.tex
\documentclass[11pt,a4paper]{article}
\usepackage[margin=24mm]{geometry}
\usepackage{amsmath,amssymb,amsthm,booktabs,tabularx,array,tikz,cite,microtype,caption,graphicx,placeins}
\usetikzlibrary{patterns}
\usepackage[hidelinks]{hyperref}
\newtheorem{proposition}{Proposition}
\newcommand{\dd}{\mathrm d}\newcommand{\bs}[1]{\boldsymbol{#1}}\newcommand{\Sph}{\mathbb S^2}
\begin{document}
\begin{center}{\Large\bfseries The enriched spectral discrete element method: a variational framework for deformable particle systems\par}\vspace{8pt}{\large Y.\,T. Feng\par}\vspace{3pt}{\small Faculty of Science and Engineering, Swansea University, Bay Campus, \\ Swansea SA1 8EN, United Kingdom\par}\end{center}
\input{00_abstract}
\input{01_introduction}
\input{02_particle}
\FloatBarrier
\input{03_contact}
\input{04_governing}
\FloatBarrier
\input{05_sphere}
\input{06_grains}
\FloatBarrier
\input{07_cases}
\FloatBarrier
\input{08_scope}
\appendix
\input{09_benchmark}

\input{references}
\end{document}

%% file: 00_abstract.tex
\begin{abstract}\noindent
In this paper a general modelling framework for deformable particle systems is established as an extension of the discrete element method (DEM). The deformation of a particle is written as a global response plus a local enrichment at each contact, less their common part, and contact is a condition on the deforming surfaces. The contacts of a particle interact through its compliance, which relates the pressures on all contacts to the surface displacement. The DEM equations for the rigid motion are supplemented by a few deformational degrees of freedom per particle, all derived from virtual work or, without friction, from one energy. Representations of shape, deformation and contact are classified by a few independent questions, so that existing methods, including DEM, are particular choices. In the realisation termed the enriched spectral discrete element method (eS-DEM), spherical harmonics describe the shape, generate the elastic fields and provide a basis for the contact pressure. When responses are computed separately, the common part is removed exactly by degree on a sphere and approximately on an irregular grain, and at finite strain it becomes a corrected contact law. Three cases illustrate the framework. For a soft sphere under self-weight, one local enrichment raises the settlement at degree three from 2.8 to 5.9\% of the diameter, against 6.1\% with finite elements. For an irregular grain under six platens, two sets of six modes predict contact forces within 0.5\% of a boundary element solution, yet one underestimates interaction stiffnesses by 60 to 72\%. In packings of $10\,000$ particles at 20\% compression, deformation raises the axial stress by 40 to 45\% over the Hertz prediction. The relative increase at matched strain suggests a hypothesised cube-root dependence on the normalised Hertz stress. The formulation is restricted to elastic particles in frictionless contact.
\end{abstract}

%% file: 01_introduction.tex
\section{Introduction}\label{sec:intro}
The discrete element method (DEM)~\cite{Cundall1979} has become one of the most effective tools for the study of granular materials~\cite{Zhu2008}. It follows the motion of individual particles and the forces transmitted between them, and thus connects processes at the particle scale with the behaviour of an assembly. In its conventional soft-contact form its efficiency rests on three simplifications: a particle is rigid, so that six degrees of freedom describe its motion however complex its shape; the normal force at a contact is an explicit function of the overlap of the two particles; and contacts are treated in pairs, with no interaction between different contacts of the same particle. As a result, the contact forces can be evaluated independently, and contacts form and disappear without remeshing. Each time step is thus naturally parallel, and simulations with up to 1.9 billion particles have been reported~\cite{Nishiura2019}.

The same simplifications, however, define the limits of the method. Deformation is not entirely absent, since the overlap represents the local indentation of the two particles and the contact law their combined resistance to it, as in the theory of Hertz~\cite{Hertz1882,Johnson1985}. The deformation of a particle as a whole is nevertheless excluded. A force at one contact affects another contact of the same particle only through rigid motion, while the surface between the contacts cannot move. Consequently, no account is given of how deformation redistributes load within a particle, or of how it brings new contacts into existence.

These effects become important when particles are pressed closely together, since the freedom to rearrange is then exhausted and the particles themselves must deform. Many products are made in this regime. Pharmaceutical tablets require a relative density above about 0.8, and the interaction among the contacts of a particle is reported to become significant from about 0.7~\cite{Giannis2021}. Similarly, the compression of battery electrodes changes the paths available for transport~\cite{Sangros2019,Manju2025}, local flattening is observed at the contacts in cold-pressed metal powders~\cite{Torresani2022}, microgels pass through openings narrower than their diameter~\cite{Bouhid2019}, and assemblies of soft grains compact far beyond the density at which rigid particles would jam~\cite{Bares2022,Treado2021}. Although these examples differ in material and scale, a common question is raised. \emph{How does the deformation of individual particles govern the behaviour of dense particulate matter, and can it be predicted at the scale of an assembly?}

The question has been approached from two directions. On the one hand, each particle may be discretised as a continuum by finite elements~\cite{Munjiza2004,Procopio2005}, material points~\cite{Nezamabadi2015} or boundary elements~\cite{Brebbia1984}. The required detail is thereby provided, but at a cost that limits the number of particles. On the other hand, the description of DEM may be extended. In nonlocal and multiple-contact laws the particle remains rigid and the force at a contact depends on the other contacts~\cite{Gonzalez2012,Brodu2015,Agarwal2018,Giannis2021a}. In other methods the particle acquires additional degrees of freedom, which describe a homogeneous strain~\cite{Shi1985,Rojek2021,Mollon2022,Li2026}, a set of deformation modes~\cite{Williams1987,Jin2011,Henzel2026}, the relative motion of bonded constituents~\cite{Potyondy2004,Giannis2023} or the evolution of the surface~\cite{Boromand2018,Wang2021}. These developments have been examined in a companion survey~\cite{Survey}.

Three observations made there are of particular relevance. First, the accuracy of the force at an existing contact gives little indication of the accuracy with which a new contact is predicted. Secondly, when a deformation of the whole particle is combined with a contact law, part of the same deformation is easily counted twice. Finally, several formulations contain a coefficient that is adjusted to a measured load, so that its value for another shape or material is uncertain. It therefore appears that a common description is needed rather than a further method, so that the choices underlying the existing methods become visible and their consequences can be assessed.

The aim of this paper is to establish a general modelling framework for systems of deformable particles by extending the discrete element method. The features on which the success of DEM rests are retained: each particle keeps its identity and its rigid motion, contacts form and disappear without remeshing, and an assembly can be advanced particle by particle. In addition, the deformation of the particles is included, together with its consequences for their contacts. The framework is general in the sense that existing methods, including DEM itself, are recovered from it by particular choices.

Each of the three components of the framework replaces one of the simplifications stated at the outset: a deformable \emph{particle}, whose motion is separated exactly into a rigid and a deformational part; \emph{contact} as a condition on two deforming surfaces, in place of an explicit law between force and overlap; and the \emph{response} of the particle as a whole, which relates the pressure on every contact to the displacement of the entire surface. Consequently, the contacts of a particle interact, and new contacts can form.

The central difficulty lies in the coexistence of two length scales. A force $F$ acting over a contact of radius $a$ on a particle of size $R$ and Young's modulus $E$ produces an indentation of order $F/(Ea)$ and a displacement of order $F/(ER)$ elsewhere on the surface. The first estimate follows from the theory of Hertz, and the second from the solution of Boussinesq~\cite{Boussinesq1885}, in which the displacement decreases with the inverse of the distance from the load~\cite[Chaps.~3 and~4]{Johnson1985}. Although the second displacement is much smaller than the first, it is through this displacement that the influence of one contact is transmitted to another and that the gap to a neighbouring particle is closed. Functions that extend over the whole particle are efficient for the smaller displacement and inefficient for the larger one, while the opposite holds for functions confined to a contact. Both are accordingly employed, and the key idea of the framework is that the deformation of a particle is the sum of a global response and a local enrichment, less the part common to both. This common part has to be removed when the two responses are determined separately and then added, because global deformation and local indentation can represent some of the same motion, and three ways of combining them are accordingly distinguished. When both form one displacement and enter one strain energy, their coupling is retained and nothing has to be subtracted, so that the removal amounts to a change of basis. When, in contrast, linear responses are computed separately, the part already represented by the global fields is identified and removed from the local response. For homogeneous deformation at finite strain, finally, this correction is approximated through the contact law.

The realisation of the framework developed here is termed the enriched spectral discrete element method (eS-DEM). Spherical harmonics describe the shape of a particle, generate its deformation and provide a basis for the contact pressure. The method was first outlined in a monograph on geometric contact mechanics~\cite{Feng2026GCM}, where the energy-conserving contact theory for rigid particles~\cite{FengECC} was extended to deformable ones and the enrichment was formulated in terms of displacements. In the present paper this formulation is extended by the general classification, the condition under which the common part may be identified with the retained response, the formulation in terms of pressure with its relation between sphere and irregular grain, and the treatment of finite strain. The consequences are examined for the surface displacement of a single particle, for the transfer of load between contacts, and for the stress in an assembly. A detailed study of the interaction between contacts and of the algorithms is left to separate work.

The framework is developed in general form in Sections~\ref{sec:particle} to~\ref{sec:govern}. Section~\ref{sec:sphere} is devoted to the sphere, for which the separation of global and local response is exact, and Section~\ref{sec:grains} to irregular grains and finite strain. Three illustrative cases are presented in Section~\ref{sec:cases}, the scope and extensions are discussed in Section~\ref{sec:extend}, and a benchmark for the resolution of contact deformation is described in Appendix~\ref{app:benchmark}.

%% file: 02_particle.tex
\section{Kinematics of a deformable particle}\label{sec:particle}
\begin{figure}[htbp]\centering
\includegraphics[width=.96\linewidth]{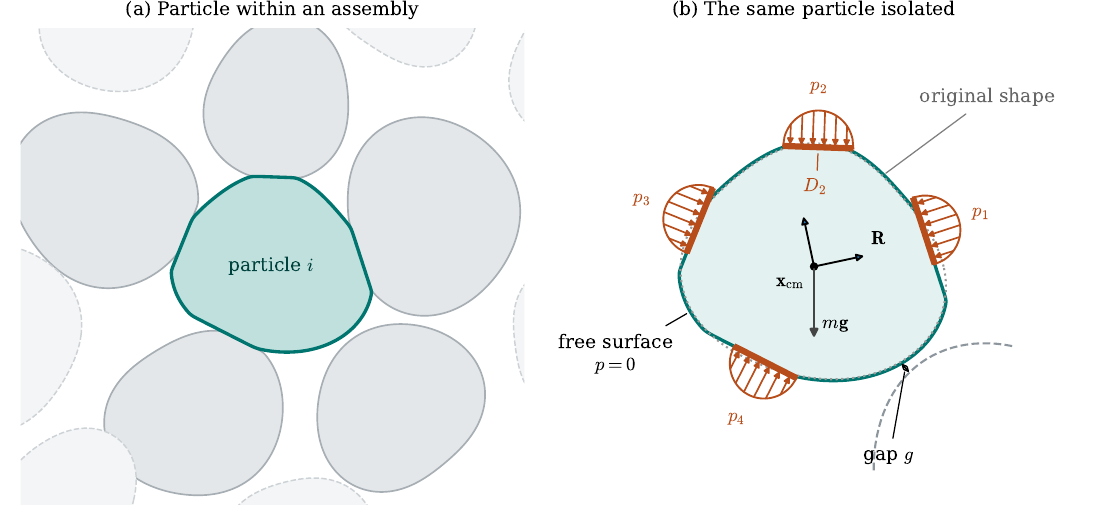}
\caption{(a) A particle within an assembly. (b) The same particle after its neighbours have been replaced by pressures $p_k$ on contact patches $D_k$. The remaining surface is free. The dotted line shows the original shape and the dashed line a neighbour not yet in contact. Deformation is exaggerated.}\label{fig:particle}
\end{figure}

Consider a particle within an assembly (Fig.~\ref{fig:particle}a). Its neighbours act on it through contacts, and it may be isolated by replacing them with their action (Fig.~\ref{fig:particle}b). Pressure then acts on a number of contact patches, while the remainder of the surface is free. Since neither the patches nor the pressures are prescribed, the problem differs from a conventional boundary-value problem, and the conditions that determine them are given in Sections~\ref{sec:contact} and~\ref{sec:govern}. The kinematic description of the particle has four elements: its rigid motion (Section~\ref{sec:motion}), its original shape (Section~\ref{sec:shape}), the deformation of the particle as a whole (Section~\ref{sec:global}) and the additional deformation near the contacts (Section~\ref{sec:local}). The rigid motion is treated exactly, whereas for the other three the possible representations are classified and the one adopted here is obtained by successive restriction.

\subsection{Body and motion}\label{sec:motion}
\paragraph{Configurations.} The subscript $i$ of a particle is dropped in this section and restored from Section~\ref{sec:contact} onwards, where $\mathbf x_i$ and $\mathbf R_i$ denote its current mass centre and rotation matrix. The original, undeformed and stress-free shape is taken as the reference configuration, which occupies a bounded domain $\Omega\subset\mathbb R^3$ with a sufficiently regular boundary $\Gamma$, outward unit normal $\mathbf N$ and constant density $\rho_0$. A material point is identified by its original position $\mathbf X$, the mass centre is $\mathbf X_{\rm cm}$, and $\mathbf Y=\mathbf X-\mathbf X_{\rm cm}$ is the relative position. By the motion $\mathbf x=\bs\varphi(\mathbf X,t)$ a current position is assigned to each material point~\cite{Ciarlet1988}, with deformation gradient $\mathbf F=\nabla\bs\varphi$, $\det\mathbf F>0$, and current boundary $\gamma=\bs\varphi(\Gamma)$.

\paragraph{Rigid motion and deformation.} For a deformable particle the rigid motion is not directly observed and has to be defined. To this end, the motion is written as
\begin{equation}\label{eq:motion}
 \bs\varphi(\mathbf X,t)=\mathbf x_{\rm cm}(t)+\mathbf R(t)\bigl[\mathbf Y+\mathbf u(\mathbf X,t)\bigr],\qquad\mathbf R\in SO(3),
\end{equation}
where $\mathbf x_{\rm cm}$ and $\mathbf R$ are the origin and the orientation of a body frame that moves with the particle, and $\mathbf u$ is the deformational displacement expressed in this frame. Since a rigid displacement may be assigned either to the frame or to $\mathbf u$, the three quantities are not determined by~\eqref{eq:motion} alone. Rigid displacements are therefore excluded from $\mathbf u$ by the conditions
\begin{equation}\label{eq:gauge}
 \int_{\Omega}\mathbf u\,\dd m=\mathbf 0,\qquad\int_{\Omega}\mathbf Y\times\mathbf u\,\dd m=\mathbf 0,\qquad\dd m=\rho_0\,\dd V ,
\end{equation}
which determine the current mass centre and the orientation of the body frame. The second is the continuum form of the Eckart condition~\cite{Eckart1935}. Let
\begin{equation}\label{eq:moment}
 \mathbf M=\int_{\Omega}(\bs\varphi-\mathbf x_{\rm cm})\otimes\mathbf Y\,\dd m .
\end{equation}
With~\eqref{eq:motion}, the second condition in~\eqref{eq:gauge} requires $\mathbf R^{\mathsf T}\mathbf M$ to be symmetric. If $\det\mathbf M>0$, exactly one rotation satisfies~\eqref{eq:gauge} with $\mathbf R^{\mathsf T}\mathbf M$ positive definite, namely the rotation in the polar decomposition of $\mathbf M$~\cite{Ciarlet1988}.

\paragraph{Interpretation.} The frame so defined is the rigid motion closest to the actual one in the mass-weighted least-squares sense,
\begin{equation}\label{eq:bestfit}
 \min_{\mathbf x_{\rm cm},\,\mathbf R}\int_\Omega\bigl|\bs\varphi-\mathbf x_{\rm cm}-\mathbf R\mathbf Y\bigr|^2\,\dd m ,
\end{equation}
and $\mathbf u$ is the displacement that remains, since~\eqref{eq:gauge} expresses the stationarity of~\eqref{eq:bestfit} and positive definiteness selects its minimum. The same construction defines the frame of a flexible body in dynamics~\cite{Veubeke1976} and of corotational finite elements~\cite{Felippa2005}. The definition of the frame is nevertheless a choice on which the mechanics does not depend, because the strain is determined by $\mathbf F^{\mathsf T}\mathbf F$.

\subsection{Representation of shape}\label{sec:shape}
By~\eqref{eq:motion}, the rigid motion, described exactly by six numbers, is separated from two fields that require a representation, namely the given original shape and the unknown deformational displacement, whereas in conventional DEM only the rigid motion is retained and $\mathbf u=\mathbf 0$. The shape is considered first.

\paragraph{Form, carrier and basis.} A shape may be specified through the body $\Omega$ or through its boundary $\Gamma$, and in either case a representation possesses three attributes, which are in principle independent. The first is its \emph{form}: an explicit description maps a parameter domain onto the shape, as spherical harmonics~\cite{Garboczi2002,Wang2021SH} or splines and NURBS~\cite{Andrade2012} do, while an implicit one defines the boundary as the zero set of a function, such as a level set~\cite{Kawamoto2016}, a superquadric~\cite{Williams1992} or a function reconstructed from data by radial basis functions~\cite{Carr2001}. The second is the \emph{carrier}, which is either a discretisation attached to the particle or a reference domain common to all particles. The third is the \emph{basis}, that is, the set of functions in which the description is expanded. A comprehensive survey of the shape representations used in DEM is given in~\cite{Feng2023Review}. The class of particular interest here is that of spectral representations.

\paragraph{Local and spectral bases.} Let $\mathcal M$ be a simple reference surface homeomorphic to $\Gamma$, which for a particle without holes is the unit sphere. An explicit description of the boundary has the general form
\begin{equation}\label{eq:generalshape}
 \mathbf X(\bs\xi)=\sum_{k}\mathbf c_k\,B_k(\bs\xi),\qquad\bs\xi\in\mathcal M ,
\end{equation}
with vectors $\mathbf c_k$ as shape coefficients and scalar functions $B_k$ as basis. The functions $B_k$ may have local support, as splines and NURBS~\cite{Hughes2005}, spherical wavelets~\cite{Schroder1995} and radial functions of compact support~\cite{Wendland1995} have.

The most widely used global functions, in contrast, are obtained as eigenfunctions of an operator defined on $\mathcal M$. On a circle the second derivative with respect to the angle yields the Fourier series, on a sphere the operator of Laplace--Beltrami yields the spherical harmonics~\cite{Muller1966}, and on a general closed surface it yields manifold harmonics~\cite{Vallet2008}. Other operators lead to Slepian functions for spatial concentration~\cite{Simons2006}, Zernike functions on a disc or ball~\cite{Bhatia1954,Novotni2004} and principal modes for the covariance of measured shapes~\cite{Cootes1995}. For a self-adjoint operator the eigenfunctions can be chosen orthogonal, so that each coefficient is determined independently, and for the operator of Laplace--Beltrami they are ordered from smooth to increasingly fine variation. The representation is thus hierarchical, and the choice of a basis is reduced to that of a domain and an operator, in which sense the term \emph{spectral} is used. The principle is not restricted to geometry. A basis for the deformation is supplied by a mechanical operator, such as the elasticity operator, whose eigenfunctions are the vibration or Steklov modes, and in Section~\ref{sec:pressure} the contact pressure is treated in the same way, with a disc as domain and the elastic response of a half-space as operator.

\paragraph{The representation adopted.} No description is superior in all respects. Level sets, for instance, are favourable for the range of shapes and for the location of contacts, whereas global analytical bases are compact and provide smooth normals and curvature, on which the local solution for a contact depends. These considerations lead to the sequence of choices in Fig.~\ref{fig:shapepath}.

\input{fig_shapepath}

 The boundary is described because contact takes place there, and the form is explicit because material points have to be identified. The map from $\mathcal M$ to $\Gamma$ is required to be a diffeomorphism, which excludes edges and corners and has to be verified for a given set of coefficients. The reference surface is the unit sphere $\Sph$, and the basis consists of the real spherical harmonics $Y_l^m$, because the same functions generate the elastic fields of Section~\ref{sec:fields}. They are formed with the associated Legendre functions without the phase $(-1)^m$, with $\cos m\varphi$ for $Y_l^m$ and $\sin m\varphi$ for $Y_l^{-m}$ ($m>0$), and are orthonormal on $\Sph$. Finally, the position vector in~\eqref{eq:generalshape} is replaced by a scalar radius,
\begin{equation}\label{eq:shape}
 \mathbf X_s(\mathbf s)=\mathbf x_c+r_0(\mathbf s)\,\mathbf s,\qquad
 r_0(\mathbf s)=\sum_{l=0}^{L_s}\sum_{m=-l}^{l}s_{lm}Y_l^m(\mathbf s)>0,\qquad\mathbf s\in\Sph ,
\end{equation}
where $\mathbf x_c$ is an interior point from which the whole boundary is visible. It is only for this last choice that the particle is required to be star-shaped. The normal and the surface element follow as
\begin{equation}\label{eq:normal}
 \mathbf N=\frac{r_0\mathbf s-\nabla_Sr_0}{\sqrt{r_0^2+|\nabla_Sr_0|^2}},\qquad
 \dd S=r_0\sqrt{r_0^2+|\nabla_Sr_0|^2}\,\dd\Omega ,
\end{equation}
with $\nabla_S$ the surface gradient on $\Sph$. Volume, mass centre and inertia are obtained by integration along the rays from $\mathbf x_c$, for instance $V=\tfrac13\int_{\Sph}r_0^3\,\dd\Omega$~\cite{Garboczi2002}. A sphere corresponds to $L_s=0$, and since size and shape separate in~\eqref{eq:shape}, similar particles share one set of coefficients after division by a reference length. Particles for which one of these choices is inappropriate may leave the sequence at that point, for example by the vector expansion~\eqref{eq:generalshape} for particles that are not star-shaped~\cite{Brechbuhler1995}, without affecting the mechanics developed below.

\subsection{Representation of deformation}\label{sec:global}
\paragraph{Relation to the representation of shape.} The shape $\mathbf X$ and the displacement $\mathbf u$ of the boundary are physically independent, but mathematically they are vector fields that can be defined on the same domain, so that the classification above applies to both. For the deformation, however, two further conditions have to be satisfied. Its representation must identify material points, which excludes a purely implicit description or a scalar radius, and it must lead to the strain energy, either through a displacement field in the interior or through the elastic response of the surface.

\paragraph{Unified and hybrid schemes.} When shape and displacement are expanded in the same basis and with the same material parametrisation,
\begin{equation}\label{eq:closed}
 \mathbf X+\mathbf u=\sum_k(\mathbf c_k+\mathbf d_k)\,B_k ,
\end{equation}
the deformed particle has the same form as the original one. This property is the principal advantage of the vector form~\eqref{eq:generalshape}, which is not shared by a scalar radius, since a deformed star-shaped particle need not remain star-shaped. Schemes in which shape and deformation employ the same family of functions will be called \emph{unified}, and those with different families \emph{hybrid}. The family may be shared even if~\eqref{eq:closed} does not hold literally. In eS-DEM, for instance, the radius of the original shape and the elastic fields are both generated by spherical harmonics, although the traces of these fields are vector functions. The four combinations that arise when each field is either discretised or expanded in global functions are shown in Table~\ref{tab:unified}.

\begin{table}[htbp]\centering\small
\caption{Combinations of the representation of shape (rows) with that of deformation (columns).}\label{tab:unified}
\begin{tabularx}{\linewidth}{@{}l>{\raggedright\arraybackslash}X>{\raggedright\arraybackslash}X@{}}
\toprule
Shape & Deformation discretised & Deformation in global functions\\\midrule
Discretised & \emph{Unified.} Finite elements~\cite{Munjiza2004}, material points~\cite{Nezamabadi2015} & \emph{Hybrid.} Level set with deformation modes~\cite{Henzel2026}\\
Global functions & \emph{Hybrid.} Harmonic surface with a displacement solved on a mesh generated from it~\cite[for the mesh]{FengSH2021} & \emph{Unified.} Spheres with homogeneous strain~\cite{Rojek2021,Mollon2022,Li2026}; eS-DEM\\
\bottomrule
\end{tabularx}
\end{table}

\paragraph{Global deformation fields.} In terms of functions defined throughout the particle the displacement is
\begin{equation}\label{eq:globalfield}
 \mathbf u^g(\mathbf X,t)=\sum_{\alpha=1}^{N_g}a_\alpha(t)\,\bs\Psi_\alpha(\mathbf X),
\end{equation}
where the fields $\bs\Psi_\alpha$ may originate from kinematics, from mechanics or from data. The simplest choice is a homogeneous deformation,
\begin{equation}\label{eq:homo_deformation}
 \bs\varphi=\mathbf x_{\rm cm}+\mathbf F\mathbf Y ,
\end{equation}
with $\mathbf F$ uniform over the particle. Its nine components comprise the rotation and six deformational degrees of freedom. In two dimensions it underlies discontinuous deformation analysis (DDA)~\cite{Shi1985}, and it is also the basis of the deformable discrete element method~\cite{Rojek2021} and the soft discrete element method~\cite{Mollon2022,Li2026}. Further fields are added in modal methods~\cite{Williams1987,Jin2011,Henzel2026}. The kinematics of these methods thus correspond to particular choices of $\bs\Psi_\alpha$. In the present work the fields are of mechanical origin and are generated by spherical harmonics (Section~\ref{sec:fields}).

\paragraph{Exclusion of rigid motion.} The conditions~\eqref{eq:gauge} are not in general a property of a basis. They can nevertheless be imposed on any basis by removing from each field its mean translation and rotation,
\begin{equation}\label{eq:removal}
 \bs\Psi_\alpha\ \to\ \bs\Psi_\alpha-\mathbf c_\alpha-\bs\theta_\alpha\times\mathbf Y,\qquad
 \mathbf c_\alpha=\frac1m\int_\Omega\bs\Psi_\alpha\,\dd m,\qquad
 \bs\theta_\alpha=\mathbf J_m^{-1}\int_\Omega\mathbf Y\times\bs\Psi_\alpha\,\dd m ,
\end{equation}
where $m$ is the mass of the particle and $\mathbf J_m$ its inertia tensor in the original configuration. By this subtraction the infinitesimal strain and the linear elastic energy of each field are unchanged. At finite strain, by contrast, the resulting fields only define a space of trial functions, and the energy has to be evaluated from the complete motion~\eqref{eq:motion}. Since the conditions are linear in $\mathbf u$, they hold for every combination of the fields, so that the polar decomposition is not required during a calculation.

\paragraph{Number and quality of the fields.} With $N_g$ global fields the number of degrees of freedom of a particle increases from six to $N_g+6$. The number of fields is, however, not a sufficient measure of their quality, since two sets of equal size may lead to very different results (Sections~\ref{sec:six} and~\ref{sec:case2}). Moreover, the shape is given, while the deformation is driven by loads that are concentrated and change their position, so that a global basis adequate for the former may be inefficient for the latter.

\subsection{Local enrichment}\label{sec:local}
\begin{figure}[htbp]\centering
\includegraphics[width=.98\linewidth]{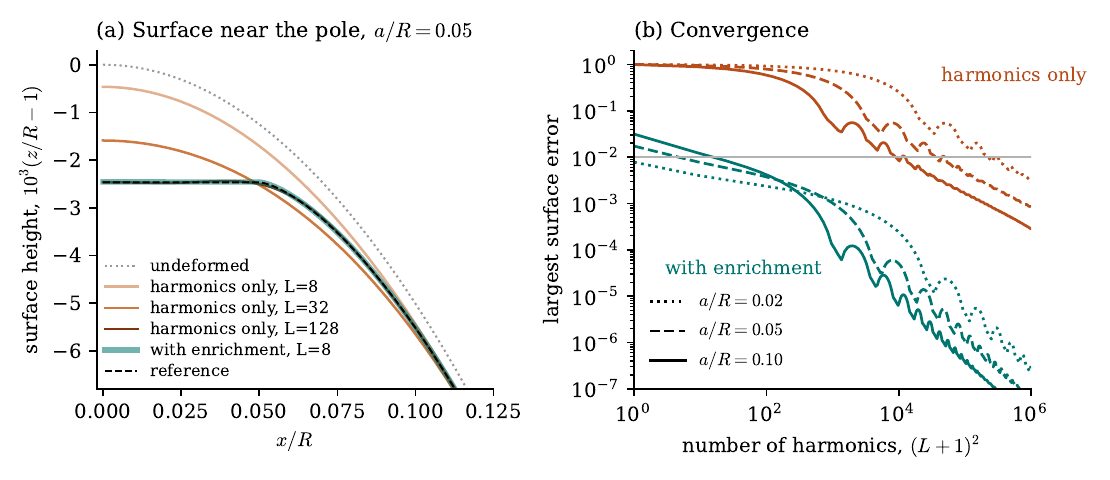}
\caption{Linear elastic sphere under a prescribed pressure on two opposite caps, $\nu=0.30$. (a) Surface near one pole for $a/R=0.05$. The curves for degree 128, for the enriched solution of degree 8 and for the reference nearly coincide. (b) Largest error of the normal displacement, relative to its value at the pole, against the number $(L+1)^2$ of harmonics through degree $L$. This number is the size of a complete basis. The axisymmetric load excites only the even zonal harmonics.}\label{fig:harmonics}
\end{figure}

\paragraph{Resolution of the contact scale.} A contact of radius $a$ on a particle of radius $R$ produces displacements with wavelengths of order $a$, which can be represented by global functions only at degrees of order $R/a$. The difficulty is common to all numerical methods, in which the resolution must be increased near the contacts and the refinement must follow them or be provided everywhere. The consequence for global functions is illustrated in Fig.~\ref{fig:harmonics}. A linear elastic sphere carries a prescribed pressure of Hertz type on two opposite caps of radius $a$, as if it were compressed between two plates. The displacement of the surface is given by a classical series in Legendre polynomials~\cite{Lamb1881,Lure1964,Sternberg1952}, in which a pressure of degree $l$ produces a displacement of the same degree with a ratio known in closed form (Section~\ref{sec:kappa}). The problem is thus defined completely by $a/R$ and $\nu$ and has an analytical solution. It is proposed as a benchmark for representations of contact deformation, and its details and reference values are given in Appendix~\ref{app:benchmark}.

Spherical harmonics through degree $L$ are compared with the same functions supplemented by a local enrichment in the two contact regions, under the same pressure. The error is the largest difference of the normal displacement from the reference, divided by the displacement at the pole. With harmonics alone the error remains below 1\% from a degree of approximately $11R/a$ onwards, which corresponds to $12\,769$, $50\,625$ and $312\,481$ harmonics for $a/R=0.10$, $0.05$ and $0.02$. With the enrichment, in contrast, a degree of at most 4 is sufficient, that is, at most 25 harmonics. The advantage is not confined to the contact. At the equator, where no load acts, an accuracy of 1\% of the local displacement requires $15\,625$ harmonics without and 81 with enrichment for $a/R=0.05$.

The addition of a known local solution is thus an alternative to refinement and to an increase of the degree. The idea is well established in enriched and generalised finite elements~\cite{Moes1999,Strouboulis2000}, in which the field near a crack tip supplements a coarse mesh, and is adopted here with a spectral background. In this benchmark, with the pressure prescribed, the required degree is thus nearly independent of the contact size.

\paragraph{Character and choices of the local part.} The local part differs from the global one in more than its extent. The number, position, size and shape of the patches are part of the solution and change with the loading, so that the problem is nonlinear even for a linear material. A local description may supply only the resultant force of a contact, a pressure of prescribed profile, or the distribution of the pressure, and its unknown may be a displacement or a pressure. The pressure is preferred for equilibrated deformation, since it is confined to the patch and the displacement follows from elasticity, whereas a displacement is required when the local field carries inertia. Here the patch is approximated by an ellipse mapped to a unit disc (Section~\ref{sec:signorini}), and the pressure is expanded in functions associated with the elastic response of a half-space, which are spherical harmonics on a hemisphere projected onto the disc (Section~\ref{sec:pressure}).

\paragraph{The common part.} The displacement caused by a contact is concentrated near the patch but decays slowly, approximately as the inverse of distance, so that its smooth remote part can already be represented by the global fields. Let $\mathbf v_k$ denote the local field of contact $k$ and $\mathcal P_g$ an operator that extracts the part contained in the global space. The deformation of the particle is
\begin{equation}\label{eq:decomp}
 \mathbf u=\underbrace{\sum_\alpha a_\alpha\bs\Psi_\alpha}_{\text{global response}}
 +\sum_k\Bigl(\underbrace{\mathbf v_k}_{\text{local enrichment}}-\underbrace{\mathcal P_g\mathbf v_k}_{\text{common part}}\Bigr).
\end{equation}
Equation~\eqref{eq:decomp} is the central statement of the framework and is illustrated in Fig.~\ref{fig:idea}. If the global and the local response are evaluated separately and added without the last term, the deformation which they share is counted twice. The local field is modified and the global one retained, because the latter is fixed for a given particle while the former moves with the contact. The contacts, however, are not separated from each other and continue to interact through the particle. The operator $\mathcal P_g$ is defined in Section~\ref{sec:response} through the strain energy, where it is also shown that an explicit subtraction is needed only for some ways of combining the two parts (Table~\ref{tab:meaning}).

\input{fig_idea}

\subsection{The discrete particle}\label{sec:discrete}
\paragraph{Degrees of freedom.} The state of a particle is described by its pose $(\mathbf x_{\rm cm},\mathbf R)$, the global amplitudes $\mathbf a$, and, for each active contact, the amplitudes of the local field and the geometry of the patch. The variation of the motion is
\begin{equation}\label{eq:virtual}
 \delta\bs\varphi=\delta\mathbf x_{\rm cm}+\delta\bs\theta\times\mathbf r+\mathbf R\,\delta\mathbf u,\qquad\mathbf r=\bs\varphi-\mathbf x_{\rm cm} ,
\end{equation}
with the spatial rotation vector $\delta\bs\theta$ defined by $\delta\mathbf R=\delta\bs\theta\times\mathbf R$. Let $z_r$ denote all independent parameters on which the displacement depends before any of them is eliminated, namely the global and local amplitudes and, where a local field depends on the geometry of its patch, the parameters of that geometry. At a fixed material point
\begin{equation}\label{eq:du}
 \delta\mathbf u=\sum_r\bs\Psi_r\,\delta z_r,\qquad\bs\Psi_r=\frac{\partial\mathbf u}{\partial z_r} ,
\end{equation}
and the velocity of a material point has the structure of~\eqref{eq:virtual}, with $\dot{\mathbf x}_{\rm cm}$, the spatial angular velocity $\bs\omega$ and the rate $\dot{\mathbf u}$.

\paragraph{A map of the framework.} The kinematic level of a formulation is determined by two independent questions, namely which global deformation is retained and in what detail the contact is described. Their combinations are shown in Table~\ref{tab:map}. Conventional DEM is the first entry. Downwards, the interaction of contacts through the particle and the possibility of new contacts caused by deformation are added, and to the right detail within a contact.

\begin{table}[htbp]\centering\small
\caption{Map of the framework. Entries denote the kinematic level of a formulation. Contact laws and solution procedures may differ.}\label{tab:map}
\begin{tabularx}{\linewidth}{@{}>{\raggedright\arraybackslash}p{.14\linewidth}>{\raggedright\arraybackslash}X>{\raggedright\arraybackslash}p{.26\linewidth}>{\raggedright\arraybackslash}p{.19\linewidth}@{}}
\toprule
Global deformation & Resultant force & Prescribed profile & Distribution\\\midrule
None & Conventional DEM~\cite{Cundall1979}, energy-conserving contact~\cite{FengECC} & & Analysis of an isolated contact\\
Homogeneous & Discontinuous deformation analysis~\cite{Shi1985}, deformable DEM~\cite{Rojek2021}, soft DEM~\cite{Mollon2022,Li2026}, eS-DEM at finite strain & & \\
Higher modes & Modal methods~\cite{Williams1987,Jin2011,Henzel2026} & eS-DEM with one force per contact, nonlocal contact laws~\cite{Gonzalez2012,Brodu2015} as a reduced form & eS-DEM with resolved pressure\\
\bottomrule
\end{tabularx}
\end{table}

\paragraph{Independent approximations.} The original shape, the global deformation, the pressure and the patch are approximated independently, with degrees $L_s$, $L_g$ and $n$ and the parameters of the ellipse. An error can thus be attributed to one of them, since an inadequate deformation space is not improved by a finer surface, nor is an incorrect patch compensated by a more detailed pressure.

%% file: fig_shapepath.tex
\begin{figure}[htbp]\centering
 \begin{tikzpicture}[>=stealth,font=\footnotesize,
  q/.style={text width=30mm,align=right},c/.style={draw=ink,fill=chosen,rounded corners=2pt,text width=38mm,align=center,minimum height=7.2mm},o/.style={text width=62mm,align=left,text=black!65}]
  \definecolor{ink}{HTML}{00756F}\definecolor{chosen}{HTML}{DDF0EE}
  \foreach \y/\q/\c/\o in {
   0/{What is described?}/{Boundary}/{Body, by a map from a simple solid},
   1/{In which form?}/{Explicit}/{Implicit: level set, superquadric},
   2/{What carries it?}/{Reference surface}/{Discretisation: mesh, point cloud},
   3/{Which basis?}/{Spectral}/{Local: splines, wavelets, radial functions},
   4/{Which domain?}/{Unit sphere}/{Torus, spheroid, general closed surface},
   5/{Which operator?}/{Laplace--Beltrami: $Y_l^m$}/{Concentration, covariance},
   6/{Which quantity?}/{Radius $r_0(\mathbf s)$}/{Position vector, support function},
   7/{Which degree?}/{$L_s$, or 0 for a sphere}/{}}{
   \node[q] at (0,-1.08*\y) {\q}; \node[c] (n\y) at (4.1,-1.08*\y) {\c}; \node[o] at (10.0,-1.08*\y) {\o};}
  \foreach \a/\b in {0/1,1/2,2/3,3/4,4/5,5/6,6/7} \draw[->,ink,thick] (n\a)--(n\b);
  \node[font=\footnotesize\itshape] at (4.1,.78) {adopted here}; \node[font=\footnotesize\itshape,anchor=west] at (6.85,.78) {alternatives};
 \end{tikzpicture}
 \caption{Path from a general shape to the description adopted here. An alternative may be selected at any level without affecting the mechanics developed below.}\label{fig:shapepath}
\end{figure}

%% file: fig_idea.tex
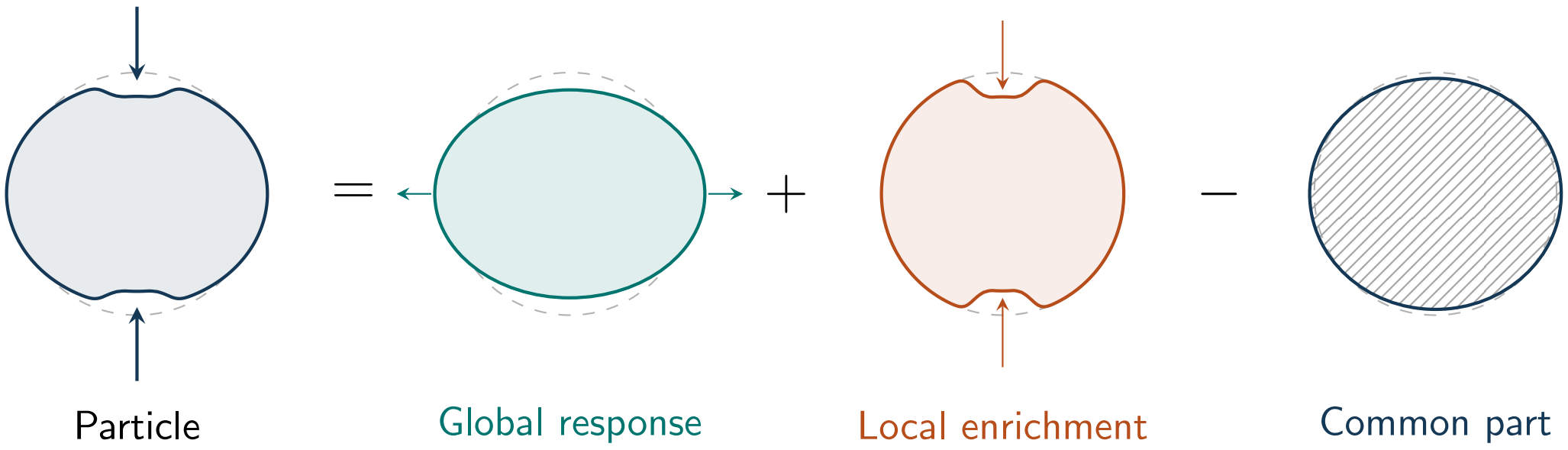
\begin{figure}[htbp]\centering
\begin{tikzpicture}[font=\small\sffamily,>=stealth]
\definecolor{ink}{HTML}{143855}\definecolor{glob}{HTML}{00756F}\definecolor{loc}{HTML}{B64D1A}
\def\ph{1.05}
\foreach \x in {0,3.75,7.5,11.25}{\draw[gray!60,dashed] (\x,0) circle (\ph);}
\begin{scope}[shift={(0,0)}]
 \fill[ink!10] plot[domain=0:360,samples=181,smooth] ({1.13*cos(\x)},{(0.97*sin(\x))*(1-0.13*exp(-((abs(sin(\x))-1)^2)/0.0012))});
 \draw[ink,thick] plot[domain=0:360,samples=361] ({1.13*cos(\x)},{(0.97*sin(\x))*(1-0.13*exp(-((abs(sin(\x))-1)^2)/0.0012))});
 \draw[->,thick,ink] (0,1.62)--(0,0.98);\draw[->,thick,ink] (0,-1.62)--(0,-0.98);
 \node at (0,-2.0) {Particle};
\end{scope}
\node at (1.875,0) {\Large$=$};
\begin{scope}[shift={(3.75,0)}]
 \fill[glob!12] (0,0) ellipse (1.17 and 0.90);\draw[glob,thick] (0,0) ellipse (1.17 and 0.90);
 \draw[->,glob] (1.2,0)--(1.5,0);\draw[->,glob] (-1.2,0)--(-1.5,0);
 \node[glob] at (0,-2.0) {Global response};
\end{scope}
\node at (5.625,0) {\Large$+$};
\begin{scope}[shift={(7.5,0)}]
 \fill[loc!10] plot[domain=0:360,samples=361] ({\ph*cos(\x)},{\ph*sin(\x)*(1-0.20*exp(-((abs(sin(\x))-1)^2)/0.0012))});
 \draw[loc,thick] plot[domain=0:360,samples=361] ({\ph*cos(\x)},{\ph*sin(\x)*(1-0.20*exp(-((abs(sin(\x))-1)^2)/0.0012))});
 \draw[->,loc] (0,1.5)--(0,0.9);\draw[->,loc] (0,-1.5)--(0,-0.9);
 \node[loc] at (0,-2.0) {Local enrichment};
\end{scope}
\node at (9.375,0) {\Large$-$};
\begin{scope}[shift={(11.25,0)}]
 \fill[pattern=north east lines,pattern color=gray!70] (0,0) ellipse (1.09 and 1.0);
 \draw[ink,thick] (0,0) ellipse (1.09 and 1.0);
 \node[ink] at (0,-2.0) {Common part};
\end{scope}
\end{tikzpicture}
\caption{The principle of eS-DEM for a particle compressed at two contacts. Dashed circles show the undeformed shape and displacements are exaggerated. The global response describes the change of shape of the whole particle, and the local enrichment describes the indentation. The part represented by both is removed so that it is counted once.}\label{fig:idea}
\end{figure}

%% file: 03_contact.tex
\section{Contact between deformable particles}\label{sec:contact}
In conventional DEM contact is commonly represented by a law that gives the force as a function of overlap. In the present framework, in contrast, contact is a condition imposed on two deforming surfaces, and the force is a result. The conditions formulated in this section determine which motions and tractions are admissible, but not how much a particle deforms under a given pressure. The latter relation involves the particle as a whole and is established in Section~\ref{sec:response}, so that no constant of the bulk material appears below. The formulation follows the established theory of contact at finite deformation~\cite{KikuchiOden1988,Laursen2002,Wriggers2006}.

\subsection{Gap and slip}\label{sec:gap}
Let $\gamma_A$ and $\gamma_B$ be the current boundaries of two particles. A material point $\mathbf X\in\Gamma_A$ with current position $\mathbf x$ is paired with its closest point $\bar{\mathbf x}=\bs\varphi_B(\bar{\mathbf X},t)$ on $\gamma_B$, which is unique when $\mathbf x$ is sufficiently close to a smooth surface. With $\mathbf n$ the unit normal to $\gamma_B$ at $\bar{\mathbf x}$, directed from $A$ to $B$, the normal gap is
\begin{equation}\label{eq:gap}
 g(\mathbf X,t)=\mathbf n\cdot(\bar{\mathbf x}-\mathbf x).
\end{equation}
Since the change of the normal and the motion of the paired point along $\gamma_B$ are both perpendicular to $\bar{\mathbf x}-\mathbf x$, the first variation on a regular branch of the projection is
\begin{equation}\label{eq:dgap}
 \delta g=\mathbf n\cdot\bigl[\delta\bs\varphi_B(\bar{\mathbf X})-\delta\bs\varphi_A(\mathbf X)\bigr].
\end{equation}
With the velocities $\mathbf v_A$ and $\mathbf v_B$ of the paired material points, the rate of the gap is $\dot g=\mathbf n\cdot(\mathbf v_B-\mathbf v_A)$ and the slip velocity $\mathbf v_T=(\mathbf I-\mathbf n\otimes\mathbf n)(\mathbf v_B-\mathbf v_A)$. A wall is a body of prescribed motion without deformation.

At small strain the gap may be referred to the original boundaries. Let $\bs\nu$ be the fixed contact normal from $A$ to $B$, $h$ the initial separation and $d$ the approach due to rigid motion. Then
\begin{equation}\label{eq:lingap}
 g=h-d+w_A+w_B,\qquad w_A=-\bs\nu\cdot\mathbf u_A,\qquad w_B=\bs\nu\cdot\mathbf u_B ,
\end{equation}
with the displacements expressed in a common frame. In this connection the direction in which $w$ is measured deserves attention. The displacement along the original surface normal $\mathbf N$ differs from that along $\bs\nu$ by a term which contains the tangential displacement and the inclination of the surface, and its relative magnitude is of order $a/R$. Although the original normal is often used without comment, its effect is not negligible, as is quantified for a sphere in Section~\ref{sec:condition}.

\subsection{Tractions and interface laws}\label{sec:interface}
Let $\mathbf t_A$ and $\mathbf t_B$ be the contact tractions on the two particles per unit original area of $\Gamma_A$. Traction continuity requires $\mathbf t_A+\mathbf t_B=\mathbf 0$, and the traction is decomposed into a pressure and a tangential part, $\mathbf t_A=-p\,\mathbf n+\bs\tau$ with $\bs\tau\cdot\mathbf n=0$.

Traction and deformation are related at two distinct levels, which are often combined. In the bulk response the traction is related to the displacement of the particle, and this relation is non-local. In an interface law, on the other hand, the traction is related to the relative motion of the two surfaces at a point, and the relation is local. Friction and adhesion belong to the second level, as in Coulomb friction~\cite{Johnson1985,Wriggers2006}, for which $|\bs\tau|\le\mu_f\,p$ with stick below the limit and $\bs\tau=\mu_f\,p\,\mathbf v_T/|\mathbf v_T|$ during slip. In contact laws for DEM the two levels are commonly merged. The tangential stiffness of the Mindlin model~\cite{Mindlin1949}, for example, represents elastic shear of the particles, whereas its slip limit is a property of the interface, and in the adhesive law of Johnson, Kendall and Roberts~\cite{JKR1971} the elasticity of the particles is combined with the energy of the surfaces. In the present work the two levels are kept separate. The remainder of this section is restricted to interfaces without friction and adhesion, for which $\bs\tau=\mathbf 0$, and the frictional case is resumed in Section~\ref{sec:twocases}.

\subsection{Hertz--Signorini--Moreau conditions}\label{sec:signorini}
The gap is restricted by impenetrability and the pressure by the absence of adhesion, and the two are linked, since pressure can act only where the gap is closed,
\begin{equation}\label{eq:signorini}
 g\ge0,\qquad p\ge0,\qquad p\,g=0\qquad\text{on }\Gamma_A .
\end{equation}
These are the Hertz--Signorini--Moreau conditions~\cite{Signorini1959,Moreau1988,Wriggers2006}, referred to below as the Signorini conditions. With the cone $\mathcal K_+=\{q:q\ge0\}$ they are equivalent to a variational inequality, $\int_{\Gamma_A}(q-p)\,g\,\dd S\ge0$ for all $q\in\mathcal K_+$ with $p\in\mathcal K_+$~\cite{DuvautLions1976,KikuchiOden1988}. Pressure acts on the contact patch $D$, the support of $p$, which may be smaller than the set $\{g=0\}$ on which the surfaces touch, and neither set is known in advance. A positive resultant force does not ensure $p\ge0$ at every point, so that an approximate solution must be examined locally as well as through its resultants.

For smooth surfaces and small contacts the patch is approximated by an ellipse in the tangent plane,
\begin{equation}\label{eq:ellipse}
 \bs\xi=\bs\xi_c+a\,\exp\!\begin{pmatrix}e_1&e_2\\e_2&-e_1\end{pmatrix}\bs\rho,\qquad |\bs\rho|\le1 ,
\end{equation}
whose two coordinates of the centre, size $a$ and distortions $e_1,e_2$ are unknowns. The exponential has unit determinant, so that the area is $\pi a^2$ and the parametrisation remains regular for a circle. The points of the particle are found by projection along the contact normal $\bs\nu$. The pressure $p_A$ of the expansion in Section~\ref{sec:pressure} is referred to the area $\dd A=|\mathbf N\cdot\bs\nu|\,\dd S$ of the tangent plane, so that $p\,\dd S=p_A\,\dd A$, with $p$ per unit original area as in Section~\ref{sec:interface}, and the two measures differ by a term of order $(a/R)^2$. For a grain pressed by rigid platens, as in Section~\ref{sec:case2}, the displacement together with the height of the original surface above the tangent plane is required to form a plane at the prescribed approach, whereas for two deformable surfaces the condition is imposed on their relative gap. On each patch this surface is fitted by five auxiliary coefficients, namely an error of the approach, two of tilt and two quadratic ones, which are obtained together with the six coefficients of a quadratic pressure by least squares at the centre and at eight equally spaced points on each of the rings $\rho=\tfrac12$, $\tfrac12\sqrt3$ and $1$, the equations of patch $k$ being divided by $a_kC_{\rm m}$. The five geometric parameters are then adjusted in an outer iteration until the auxiliary coefficients vanish, which determines mainly the size, the centre and the shape of the patch. After convergence the sign of the pressure inside and the gap outside the patch are checked at sampled points, which does not guarantee the conditions everywhere. Patches that merge or divide are outside this description, and the expansion of the pressure is given in Section~\ref{sec:pressure}.

\subsection{Work and generalised forces}\label{sec:genforce}
The virtual work of the contact pressure on the pair is $\int_Dp\,\delta g\,\dd S$, and substitution of~\eqref{eq:dgap} and~\eqref{eq:virtual} gives
\begin{equation}\label{eq:vwork}
 \int_Dp\,\delta g\,\dd S=\sum_{i=A,B}\bigl(\mathbf f_i\cdot\delta\mathbf x_i+\mathbf m_i\cdot\delta\bs\theta_i+\sum_rQ_{ir}\,\delta z_{ir}\bigr),
\end{equation}
where $z_{ir}$ are the parameters of the displacement of particle $i$ in~\eqref{eq:du}. For particle $A$,
\begin{equation}\label{eq:forces}
 \mathbf f_A=-\int_Dp\,\mathbf n\,\dd S,\qquad
 \mathbf m_A=-\int_D\mathbf r_A\times p\,\mathbf n\,\dd S,\qquad
 Q_{Ar}=-\int_Dp\,\mathbf n\cdot\mathbf R_A\bs\Psi_r\,\dd S ,
\end{equation}
and the expressions for $B$ have the opposite sign and are evaluated at the paired points. With friction, $-p\,\mathbf n$ is replaced by $\mathbf t_A$. The force, the moment and the generalised forces are thus supplied by one traction field, so that no point of application has to be assumed, and linear and angular momentum are balanced at each contact.

The generalised force depends on the distribution of the pressure. For a global field of degree $l$, the resultant determines the leading term, while the first moments of the pressure enter with a relative magnitude of order $l\,a/R$. The resultant is therefore sufficient for fields that vary slowly over the patch, but otherwise a particle may be deformed differently by two pressures with equal resultants. The levels of local description in Table~\ref{tab:map} are distinguished by this observation.

\subsection{Contact kinematic identity and power}\label{sec:cki}
Since the velocity of a material point has the structure of~\eqref{eq:virtual}, the rate of the gap separates into a rigid and a deformational part,
\begin{equation}\label{eq:cki}
 \dot g=\underbrace{\mathbf n\cdot\bigl[(\dot{\mathbf x}_B+\bs\omega_B\times\mathbf r_B)-(\dot{\mathbf x}_A+\bs\omega_A\times\mathbf r_A)\bigr]}_{\text{rigid motion}}
 +\underbrace{\mathbf n\cdot\bigl(\mathbf R_B\dot{\mathbf u}_B-\mathbf R_A\dot{\mathbf u}_A\bigr)}_{\text{deformation}} .
\end{equation}
This is the contact kinematic identity of the energy-conserving contact theory~\cite{Feng2026GCM} on the configuration space of deformable particles. For rigid particles the second part is absent, so that any normal approach is excluded in persistent contact, whereas for deformable particles only the sum has to vanish. The power of the contact tractions on the pair is
\begin{equation}\label{eq:power}
 \mathcal P_c=\int_D\bigl(p\,\dot g-\bs\tau\cdot\mathbf v_T\bigr)\,\dd S .
\end{equation}
In smooth persistent contact the first term vanishes, while the second is never positive and represents the frictional dissipation. Without friction, energy is transferred by the contact between the particles, and between their rigid motion and their deformation, without being stored or dissipated, although the work on either particle is in general not zero. In overlap models, by contrast, an energy is assigned to a small penetration and is stored by the interface itself, which leads to the conservative contact laws of DEM.

\subsection{Formation of new contacts}\label{sec:prospective}
The gap is defined on the entire boundary, and the growth of an existing patch has to be distinguished from the formation of a new contact. For a specified neighbour that is not yet in contact, let $\Gamma_{\rm c}$ be a candidate region of the unloaded surface, separate from the existing patches. A new contact forms when the minimum of the gap to this neighbour first reaches zero from positive values,
\begin{equation}\label{eq:initiation}
 \min_{\mathbf X\in\Gamma_{\rm c}}g(\mathbf X,t)=0 .
\end{equation}
Until that instant the pressure on $\Gamma_{\rm c}$ is zero, so that the event is governed entirely by the displacement of a free surface. For a particle under existing loads that is approached by a rigid plane of normal $\mathbf m$, the linearised gap~\eqref{eq:lingap} gives the position of the plane at first contact,
\begin{equation}\label{eq:onset}
 d_*=-\mathbf m\cdot\mathbf d_{\rm r}+\min_{\mathbf X\in\Gamma_{\rm c}}\{h(\mathbf X)+w(\mathbf X)\},\qquad w=-\mathbf m\cdot\mathbf u ,
\end{equation}
where $\mathbf d_{\rm r}$ is the rigid translation caused by the existing loads. For two approximations with the same original geometry, candidate region and direction the difference is bounded by
\begin{equation}\label{eq:onsetbound}
 |\Delta d_*|\le|\mathbf m\cdot\Delta\mathbf d_{\rm r}|+\max_{\Gamma_{\rm c}}|\Delta w| .
\end{equation}
An error of the displacement near the point of closest approach can consequently be transmitted to $d_*$ without attenuation. The forces at the existing contacts, in contrast, are governed by the much larger displacement within the patches, and their accuracy gives no bound on this error. The formation of contacts is accordingly a separate test of a deformable particle model. Once a contact has formed, the surface may be pushed outwards by neighbouring contacts, so that its loss is decided by its pressure and not by its rigid approach.

%% file: 04_governing.tex
\section{Governing equations and particle response}\label{sec:govern}
The motion of the particles and the contact conditions are now combined. The equations are first obtained from virtual work, which applies with and without friction, and frictionless contact is subsequently developed from an energy. The section is concluded with the elastic response of a particle, the elastic fields and an outline of the solution.

\subsection{Governing equations from virtual work}\label{sec:vw}
Let $\mathbf P$ be the first Piola--Kirchhoff stress. For all admissible variations of the form~\eqref{eq:virtual},
\begin{equation}\label{eq:vwall}
 \sum_i\Bigl[\int_{\Omega_i}\ddot{\bs\varphi}_i\cdot\delta\bs\varphi_i\,\dd m+\int_{\Omega_i}\mathbf P:\nabla\delta\bs\varphi_i\,\dd V\Bigr]
 =\delta W_{\rm ext}+\sum_c\int_{D_c}\bigl(p\,\delta g-\bs\tau\cdot\delta\mathbf g_T\bigr)\dd S ,
\end{equation}
where $\delta\mathbf g_T$ is the tangential part of the relative virtual displacement and $c$ denotes the contacts. Since no work is performed by the stress in a rigid motion, independent variation of the pose and of the amplitudes of fields $\bs\Psi_\alpha$ fixed in the particle gives
\begin{align}
 m_i\ddot{\mathbf x}_i&=\mathbf f_i^{\rm ext}+\sum_c\mathbf f_i^{\,c}, &&\text{(translation)}\label{eq:trans}\\
 \dot{\mathbf h}_i&=\mathbf m_i^{\rm ext}+\sum_c\mathbf m_i^{\,c}, &&\text{(rotation)}\label{eq:rot}\\
 \sum_\beta M_{\alpha\beta}\ddot a_\beta+G_\alpha+\int_{\Omega_i}\mathbf P:\mathbf R_i\nabla\bs\Psi_\alpha\,\dd V&=Q_\alpha^{\rm ext}+\sum_cQ_\alpha^{\,c}, &&\text{(deformation)}\label{eq:modal}
\end{align}
together with the contact conditions of Section~\ref{sec:contact}. Here $\mathbf h_i$ is the angular momentum about the current mass centre, $M_{\alpha\beta}=\int\bs\Psi_\alpha\cdot\bs\Psi_\beta\,\dd m$ the modal mass, and $G_\alpha$ the projection on $\bs\Psi_\alpha$ of the Euler, Coriolis and centrifugal accelerations relative to the body frame. Apart from the choice of the fields, no approximation has been made. Equation~\eqref{eq:modal} assumes fields fixed in the particle. Variation of the remaining parameters $z_{ir}$ gives one further equation for each of them, which is used here only in equilibrium, since the acceleration of a field that moves or changes its scale also contains derivatives of the field with respect to these parameters. No equation is required for parameters that have been eliminated, as are the local fields when the response is expressed by a compliance. Equations~\eqref{eq:trans} and~\eqref{eq:rot} are those of DEM, so that an assembly may still be advanced particle by particle. By~\eqref{eq:modal} a small number of degrees of freedom is added for each particle, while the contact law is replaced by the contact conditions.

\subsection{Material}\label{sec:material}
The constitutive behaviour enters only through $\mathbf P$. The present work is restricted to hyperelastic materials, $\mathbf P=\partial\psi/\partial\mathbf F$, with stored energy $\psi$ per unit original volume and strain energy
\begin{equation}\label{eq:strainenergy}
 W_i=\int_{\Omega_i}\psi(\mathbf F)\,\dd V ,
\end{equation}
which by frame indifference~\cite{Ciarlet1988} depends on $\mathbf u_i$ and not on the pose. At small strain, $\psi=\tfrac12\lambda(\operatorname{tr}\bs\varepsilon)^2+\mu\,\bs\varepsilon:\bs\varepsilon$, with $\bs\varepsilon$ the strain in the frame of the particle. At finite strain a compressible neo-Hookean material is employed,
\begin{equation}\label{eq:nh}
 \psi=\tfrac12\mu\bigl(J^{-2/3}\,\mathbf F:\mathbf F-3\bigr)+\tfrac14K\bigl(J^2-1-2\ln J\bigr),\qquad J=\det\mathbf F,
\end{equation}
with bulk modulus $K=\lambda+\tfrac23\mu$~\cite{Simo1985}. The volumetric term is stated explicitly, because several forms are in use which agree only at small strain.

\subsection{Frictionless and frictional contact}\label{sec:twocases}
Equations of different structure are obtained in the two cases. Without friction, no net work is performed by the contact tractions in persistent contact, and the problem is governed by an energy. A stable equilibrium is then a local minimum under the Signorini conditions, a reduced potential exists on a regular branch, and the stiffness between contacts is symmetric on that branch. With friction this structure is lost. Equations~\eqref{eq:trans}--\eqref{eq:modal} remain valid, with the generalised forces obtained from the complete traction. However, the Coulomb limit $\mu_fp$ depends on the solution, so that the coupled normal and tangential law does not derive from a single ordinary potential. For a given pressure the slip rule alone does possess the dissipation potential $\mu_f\,p\,|\mathbf v_T|$, and for the coupled law a bipotential has been proposed~\cite{deSaxce1998}. Consequently, equilibrium states depend on the path by which they are reached and need not be unique. Moreover, the tangential stiffness of the Mindlin theory~\cite{Mindlin1949} already contains the shear of the particle near the contact, so that its addition to a deformable particle would count part of this shear twice.

\subsection{Action, balances and the energy-conserving contact theory}\label{sec:action}
By Hamilton's principle~\cite{Lanczos1970}, the smooth motion with frictionless contact and conservative external loads of time-independent potential $V_{\rm ext}$ is characterised by the stationarity of the action
\begin{equation}\label{eq:action}
 \mathcal S=\int_{t_1}^{t_2}\Bigl[\sum_i\bigl(T_i-W_i\bigr)-V_{\rm ext}+\sum_c\int_{\Gamma_c}p\,g\,\dd S\Bigr]\dd t,\qquad p\in\mathcal K_+ ,
\end{equation}
where $T_i=\tfrac12\int|\dot{\bs\varphi}_i|^2\dd m$ is the kinetic energy and $\Gamma_c$ a candidate interface that contains the patch. The pressure is the Lagrange multiplier of the condition $g\ge0$~\cite{Laursen2002}, and only one-sided variations with respect to it are admissible, which yield the variational inequality of Section~\ref{sec:signorini}. By variation with respect to the motion, equations~\eqref{eq:trans}--\eqref{eq:modal} are reproduced, with the elastic term in~\eqref{eq:modal} equal to $\partial W_i/\partial a_\alpha$. The equivalent constrained Hamiltonian formulation is given in~\cite{Feng2026GCM}. The energy balance
\begin{equation}\label{eq:balance}
 \frac{\dd}{\dd t}\Bigl[\sum_i(T_i+W_i)+V_{\rm ext}\Bigr]=\mathcal P_{\rm wall}
\end{equation}
follows by use of~\eqref{eq:power}, where $\mathcal P_{\rm wall}$ is the power supplied by moving walls. For stationary walls the energy is therefore conserved, and momentum is conserved when the external resultants vanish. These are properties of the continuous equations in smooth motion, whereas impact and numerical integration require separate consideration. The relation to the energy-conserving contact theory~\cite{FengECC} is now apparent, since the contact energy of overlapping rigid particles is replaced by the strain energy of the particles, while the variational structure is retained.

\subsection{Inertia of deformation and the reduced potential}\label{sec:reduce}
Whether the inertia of deformation is retained depends on the duration of the loading in comparison with the longest natural period of the particle. As an example, two aluminium spheres of radius 50\,mm ($E=70$\,GPa, $\nu=0.33$, $\rho_0=2700$\,kg/m$^3$) collide head-on with 1\,m/s each, that is, at a relative velocity of 2\,m/s. With the static axisymmetric fields of degrees 0, 2 and 4, and the Hertz law applied to the approach that remains after the displacement of the poles, the longest period of the modes is 35\,$\mu$s and the duration of contact according to Hertz~\cite{Johnson1985} is 263\,$\mu$s, about seven and a half times longer. After separation only a fraction $6.5\times10^{-6}$ of the initial kinetic energy remains in vibration. Since the common part is not subtracted and the restriction to even degrees is a truncation, the calculation illustrates the exchange of energy and not the accuracy of the compliance. The separation of the time scales suggests that the deformation may be treated as equilibrated in such cases, although the motion of the particles remains dynamic. The small residual energy is consistent with this, but it is not by itself a measure of the departure from equilibrium during contact.

For equilibrated deformation the parameters $\mathbf z$ of the displacement are determined by the current poses $\mathbf q$ of all particles. It is assumed that their inertia is negligible and that the external potential depends on the poses only, as for uniform gravity. Then
\begin{equation}\label{eq:wred}
 W_{\rm red}(\mathbf q)=\sum_iW_i\bigl(\mathbf z_i^*(\mathbf q)\bigr),
\end{equation}
where $\mathbf z^*(\mathbf q)$ is a local minimiser of $\sum_iW_i$ under $g\ge0$, followed along a stable branch. Let $\mathbf z^*$ depend smoothly on $\mathbf q$ along a branch on which the set of active constraints is unchanged. Since the Lagrangian $\sum_iW_i-\sum_c\int p\,g\,\dd S$ is then stationary with respect to $\mathbf z$, the derivative of $W_{\rm red}$ along the branch reduces to the explicit derivative with respect to $\mathbf q$, which by~\eqref{eq:vwork} is the negative of the contact forces and moments. If $W_{\rm red}$ is twice continuously differentiable, the work-conjugate reactions to independent closures $\delta_1,\dots,\delta_n$, positive in compression, consequently satisfy
\begin{equation}\label{eq:recip}
 F_i=\frac{\partial W_{\rm red}}{\partial\delta_i},\qquad K_{ij}=\frac{\partial F_i}{\partial\delta_j}=K_{ji},
\end{equation}
where symmetry follows from the equality of mixed derivatives. When a contact forms or opens, only one-sided derivatives may exist. With the deformation eliminated, the particles thus interact as rigid bodies through a potential that depends on all neighbours simultaneously. The coefficient $K_{ij}$ measures the change of force at contact $i$ due to a movement at contact $j$, and hence the interaction that is absent from a description in pairs.

\subsection{Members of the framework}\label{sec:members}
Several existing descriptions can be recovered from the framework by definite operations (Table~\ref{tab:members}). In conventional DEM, as far as its conservative normal part is concerned, the deformation of the particles is suppressed and an energy of overlap is prescribed for each contact,
\begin{equation}\label{eq:pair}
 W_{\rm red}(\mathbf q)\approx\sum_cU_c(\delta_c)\qquad\Rightarrow\qquad K_{ij}=0\quad(i\ne j)
\end{equation}
for independent closures at fixed pose. The coefficients that vanish cannot be restored by any choice of the functions $U_c$. If, on the other hand, the deformation is suppressed and impenetrability is retained without an overlap energy, the particles are rigid bodies in unilateral contact~\cite{Moreau1988,Jean1999}, to which an impact law must be added. The two rigid descriptions are therefore different, and only the second is approached when the stiffness increases without limit.

\begin{table}[htbp]\centering\small
\caption{Descriptions recovered from the framework. The correspondence concerns the kinematics and the energy of deformation. Contact laws and numerical procedures may differ.}\label{tab:members}
\begin{tabularx}{\linewidth}{@{}>{\raggedright\arraybackslash}p{.37\linewidth}>{\raggedright\arraybackslash}X>{\raggedright\arraybackslash}p{.21\linewidth}@{}}
\toprule
Operation & Description recovered & Correspondence\\\midrule
Suppress deformation, specify an overlap energy & Conventional DEM~\cite{Cundall1979}, energy-conserving contact~\cite{FengECC} & Exact for conservative normal forces\\
Suppress deformation, retain impenetrability & Contact dynamics of rigid bodies~\cite{Moreau1988,Jean1999} & Limit, with an impact law\\
Homogeneous deformation & Pseudo-rigid particles~\cite{Cohen1988}, deformable and soft DEM~\cite{Rojek2021,Mollon2022,Li2026} & Kinematics\\
Global modes without enrichment & Modal methods~\cite{Williams1987,Henzel2026} & Kinematics\\
Prescribed pressure profile, deformation eliminated & Nonlocal contact laws~\cite{Gonzalez2012,Brodu2015} & With further approximation of the response\\
Finite element space as global space & Multi-particle finite elements~\cite{Procopio2005} & Formal\\
\bottomrule
\end{tabularx}
\end{table}

The existing methods may also be distinguished by the treatment of the common part. In the interpretation adopted here, it is absorbed in some of them by calibration of the contact law against finite element solutions, as in the soft DEM~\cite{Li2026}. In the deformable DEM~\cite{Rojek2021}, by contrast, the contact stiffness is an independent parameter, and the question is transferred to its choice. In formulations based on a single energy for a single displacement field it does not arise.

The variational formulation of Henzel and Karapiperis~\cite[Section~3.2 for the contact law]{Henzel2026} is closest to the present one. In that formulation general deformation modes are admitted, the changing surface is represented by level sets, and the contact formulation of the rigid method is retained. The present framework differs from it in two respects: the local response is part of the elastic solution, and the deformation common to the global and local descriptions is treated explicitly. In addition, all fields of a given harmonic degree are retained together in the analytical construction for the sphere, so that its deformation space has no preferred orientation.

\subsection{Elastic response of a particle and the common part}\label{sec:response}
The relation between contact pressure and surface displacement has not been specified so far. It is a property of the particle as a whole and is established here for linear elasticity in the moving frame, on which basis the common part in~\eqref{eq:decomp} receives a precise meaning.

\paragraph{Surface response.} Let $\mathcal V$ be the space of displacements with finite strain energy that satisfy~\eqref{eq:gauge}, and let
\begin{equation}\label{eq:energyproduct}
 a(\mathbf u,\mathbf w)=\int_\Omega\bs\varepsilon(\mathbf u):\mathbb C:\bs\varepsilon(\mathbf w)\,\dd V
\end{equation}
be the bilinear form of linear elasticity, with $\bs\varepsilon(\mathbf u)=\tfrac12(\nabla\mathbf u+\nabla\mathbf u^{\mathsf T})$ and the elasticity tensor $\mathbb C$, for an isotropic material $\mathbb C:\bs\varepsilon=\lambda(\operatorname{tr}\bs\varepsilon)\mathbf I+2\mu\,\bs\varepsilon$. As $\mathcal V$ contains no rigid displacement, $a(\cdot,\cdot)$ is an inner product by Korn's inequality~\cite{Ciarlet1988}. A normal pressure $p$ on the boundary produces the displacement $\mathbf u\in\mathcal V$ for which
\begin{equation}\label{eq:weak}
 a(\mathbf u,\mathbf w)=\ell_p(\mathbf w)\quad\forall\,\mathbf w\in\mathcal V,\qquad
 \ell_p(\mathbf w)=-\int_\Gamma p\,\mathbf N\cdot\mathbf w\,\dd S .
\end{equation}
The conditions~\eqref{eq:gauge} act as constraints, so that a resultant force not in equilibrium is balanced by a uniform body force, as in uniform acceleration, whereas a resultant moment requires angular acceleration or a restraint of the orientation. Elimination of the interior leads to the Poincar\'e--Steklov operator from surface displacement to surface traction~\cite{Quarteroni1999,Feng2026GCM}, of whose inverse only a part is needed for contact. With $\mathcal B\mathbf u=-\mathbf N\cdot\mathbf u$ the inward normal displacement and $\mathcal A$ the elastic operator on $\mathcal V$ defined by~\eqref{eq:energyproduct}, the normal compliance is
\begin{equation}\label{eq:cdef}
 \mathcal C=\mathcal B\,\mathcal A^{-1}\mathcal B^*,\qquad w=\mathcal Cp .
\end{equation}
The tangential displacement is not prescribed but adjusts freely, since the tangential traction is zero, a distinction that becomes important in Section~\ref{sec:six}. Accordingly, the strain energy is
\begin{equation}\label{eq:compliance}
 W=\tfrac12a(\mathbf u,\mathbf u)=\tfrac12\langle p,\mathcal Cp\rangle,\qquad
 \langle p,q\rangle=\int_\Gamma p\,q\,\dd S .
\end{equation}
The operator $\mathcal C$ exists for any admissible shape, is symmetric and, in particular, non-local, because a pressure on one contact displaces the entire surface. In any contact law in which the force at a contact depends on the approach at the same contact only, $\mathcal C$ is replaced by a local relation.

\paragraph{Retained response.} Let $\mathcal V_g\subset\mathcal V$ be the global space and $\mathbf u_g\in\mathcal V_g$ the solution of~\eqref{eq:weak} restricted to it, with compliance $\mathcal C_g$. By Galerkin orthogonality,
\begin{equation}\label{eq:ritz}
 \langle p,(\mathcal C-\mathcal C_g)p\rangle=a(\mathbf u-\mathbf u_g,\mathbf u-\mathbf u_g)\ \ge0 .
\end{equation}
The difference $\mathcal C_{\rm res}=\mathcal C-\mathcal C_g$ is the residual compliance known from component mode synthesis~\cite{MacNeal1971,Rubin1975}, and it is the response that the local enrichment has to supply.

\paragraph{Projection.} The operator $\mathcal P_g:\mathcal V\to\mathcal V_g$ in~\eqref{eq:decomp} is defined as the orthogonal projection in the energy product,
\begin{equation}\label{eq:projection}
 a(\mathbf v-\mathcal P_g\mathbf v,\mathbf w_g)=0\quad\forall\,\mathbf w_g\in\mathcal V_g ,
\end{equation}
so that the remaining field $\mathbf v-\mathcal P_g\mathbf v$ shares no strain energy with the global space.
\begin{proposition}[Common part of a local field]\label{prop:common}
Let $\mathbf u_g$ be the solution of~\eqref{eq:weak} in $\mathcal V_g$ under the pressure $p$. For any $\mathbf v\in\mathcal V$,
\begin{equation}\label{eq:defect}
 a(\mathcal P_g\mathbf v-\mathbf u_g,\mathbf w_g)=a(\mathbf v,\mathbf w_g)-\ell_p(\mathbf w_g)\quad\forall\,\mathbf w_g\in\mathcal V_g .
\end{equation}
In particular, if $\mathbf v$ is the elastic solution under $p$, then $\mathcal P_g\mathbf v=\mathbf u_g$.
\end{proposition}
The result follows from $a(\mathcal P_g\mathbf v,\mathbf w_g)=a(\mathbf v,\mathbf w_g)$ and $a(\mathbf u_g,\mathbf w_g)=\ell_p(\mathbf w_g)$, together with coercivity. The part to be removed from an exact local field is therefore the response which the global space already gives under the same load. The local field is, however, usually an approximation, such as the solution for a half-space, which satisfies~\eqref{eq:weak} only approximately on a particle of finite size, and the consequence is measured by~\eqref{eq:defect}. In fact, the two fields agree in $\mathcal V_g$ if and only if $\mathbf v$ and $p$ perform the same work on every retained field.

\paragraph{Double counting of the common part.} Whether the common part is counted twice depends on how the two descriptions are combined, and not on whether the global and local fields are geometrically separate. Fields that are orthogonal geometrically may still be coupled by the stiffness, and double counting is prevented only by orthogonality in the energy product or by retention of the coupling. If the global and local fields form one displacement and are inserted in one strain energy, their coupling is retained. Orthogonalisation then changes only the basis and not the solution, and nothing is counted twice. If, in contrast, the retained response $\mathcal C_g$ and a local compliance $\mathcal C_{\rm loc}$ are evaluated separately and added, their common part is included in both. As the global space is enlarged and $\mathcal C_g$ converges to $\mathcal C$, the sum approaches $\mathcal C+\mathcal C_{\rm loc}$, so that the error does not diminish with refinement. For any load and observation for which the local compliance already represents the complete particle, as for a contact law calibrated on whole particles, the result is twice the correct one.

\begin{table}[htbp]\centering\small
\caption{Three constructions that combine global and local deformation, and the meaning of the common part in each.}\label{tab:meaning}
\begin{tabularx}{\linewidth}{@{}>{\raggedright\arraybackslash}p{.22\linewidth}>{\raggedright\arraybackslash}X>{\raggedright\arraybackslash}p{.24\linewidth}>{\raggedright\arraybackslash}p{.10\linewidth}@{}}
\toprule
Construction & Treatment of the common part & Status & Sections\\\midrule
One displacement and one strain energy & All coupling terms are retained. Orthogonalisation improves conditioning & No subtraction needed for any basis & \ref{sec:highermodes}, \ref{sec:case1}\\
Retained linear response and a separate local compliance & The resolved part is removed from the pressure and from the resulting displacement & Exact by degree on a sphere, approximate on an irregular grain & \ref{sec:sphere}, \ref{sec:irregular}\\
Homogeneous finite strain and an indentation law & The force--approach relation is corrected & A specified approximate model & \ref{sec:corrected}\\
\bottomrule
\end{tabularx}
\end{table}

The three constructions used in this paper are distinguished in Table~\ref{tab:meaning}. In the second, the removal acts on both the pressure and the displacement, by which reciprocity between contacts is ensured in general, whereas on a sphere, where the operators commute, a removal on one side is sufficient. In the third, neither superposition nor a fixed energy product is available. The principle is retained, but its realisation is a constitutive approximation, and its accuracy has consequently to be established by comparison.

\subsection{Elastic fields for any shape}\label{sec:fields}
The global fields announced in Section~\ref{sec:global} are solutions of the homogeneous equations of linear elasticity,
\begin{equation}\label{eq:navier}
 \mu\,\Delta\mathbf u+(\lambda+\mu)\nabla(\nabla\cdot\mathbf u)=\mathbf 0 .
\end{equation}
Let $\mathbf y=\mathbf X-\mathbf x_c$, $r=|\mathbf y|$, and let $H_{lm}=(r/R_s)^lY_l^m$ be the regular solid harmonics with a fixed length $R_s$. Three families of solutions are
\begin{align}\label{eq:trefftz}
 \mathbf u^{\rm H}_{lm}&=\nabla H_{lm} & (l&\ge2),\nonumber\\
 \mathbf u^{\rm K}_{lm}&=\alpha_lr^2\nabla H_{lm}+\beta_lH_{lm}\,\mathbf y & (l&\ge0),\\
 \mathbf u^{\rm T}_{lm}&=\mathbf y\times\nabla H_{lm} & (l&\ge2),\nonumber
\end{align}
with $\alpha_l=-(l+5-4\nu)$ and $\beta_l=2[(3-4\nu)l+1-2\nu]$, the omitted degrees generating rigid displacements. Through degree $L_g$ there are $3(L_g+1)^2-8$ fields, from which rigid displacements are removed by~\eqref{eq:removal}. Such Trefftz functions~\cite{Kita1995} satisfy the equations in the interior identically, so that only the boundary conditions remain to be approximated. Being polynomials, they are independent of the shape of the particle before the removal~\eqref{eq:removal}, and their energy products reduce to surface integrals,
\begin{equation}\label{eq:amatrix}
 A_{\alpha\beta}=a(\bs\Psi_\alpha,\bs\Psi_\beta)=\int_\Gamma\bs\Psi_\alpha\cdot\bs\sigma(\bs\Psi_\beta)\mathbf N\,\dd S .
\end{equation}
Torsion is described by the third family, which is not excited by normal pressure on a sphere but is required for irregular particles and for friction. For $-1<\nu<\tfrac12$ the displacements of homogeneous strain are spanned, up to rigid displacements, by $\mathbf u^{\rm K}_{00}$, which is proportional to $(1-2\nu)\mathbf y$, and the five fields $\mathbf u^{\rm H}_{2m}$, since the gradient of the harmonic quadratic form $\tfrac12\mathbf y\cdot\mathbf D\mathbf y$ gives any isochoric part $\mathbf D\mathbf y$. Homogeneous deformation is thus the lowest member of the family. The complete set of degree two, however, also contains the cubic fields $\mathbf u^{\rm K}_{2m}$ and the torsional fields, and this difference is important in Sections~\ref{sec:six} and~\ref{sec:case2}.

\subsection{Solution procedure}\label{sec:solution}
The unknowns occur at three levels, namely the poses at the level of the assembly, the global amplitudes at that of the particle, and the pressure and geometry of the patches at that of the contact. Their treatment is determined by two choices that are independent, although they are sometimes confused: whether the deformation retains its inertia or is equilibrated, and whether the motion is advanced explicitly or solved implicitly. Rigid motion and deformation are not coupled through the mass matrix by~\eqref{eq:gauge}, apart from terms that vanish with the deformation, but they are coupled through the contact, since the gap depends on both and the same pressure acts on both. If the inertia of deformation is retained, the time step of an explicit scheme is limited by the highest natural frequency, which increases with the degree of the fields. Equilibration removes this limit and is preferred for large packings under slow loading. For linear elasticity the response of a particle depends only on its shape and Poisson's ratio, apart from scaling with size and modulus, so that it is computed once and shared by all similar particles. At finite strain, by contrast, only the geometry of the original shape can be reused. Small residuals of the equations do not, however, ensure that the pressure is nowhere tensile or that the surfaces do not penetrate outside the patches, and these conditions are checked separately.

%% file: 05_sphere.tex
\section{The sphere}\label{sec:sphere}
For a sphere under small strain the preceding developments can be carried out in closed form. By rotational symmetry the elastic response is separated by harmonic degree, and as a result the removal of the common part becomes exact. Two limitations should, however, be noted. With a finite degree the response at higher degrees is still approximated, and errors in the contact conditions are not removed by an exact response.

\subsection{Elastic response}\label{sec:kappa}
Let a sphere of radius $R$ carry a normal pressure proportional to $Y_l^m$ without tangential traction. For $l\ge2$ the displacement is a combination of $\mathbf u^{\rm H}_{lm}$ and $\mathbf u^{\rm K}_{lm}$, whose ratio is determined by the condition of zero tangential traction. The normal displacement is proportional to the same harmonic, and the ratio of pressure to displacement is
\begin{equation}\label{eq:kappa}
 \kappa_l=\frac{2\mu(l-1)}{R}\,\frac{l^2+(1+2\nu)l+1+\nu}{2(1-\nu)l^2+\nu l-(1-2\nu)}\quad(l\ge2),\qquad
 \kappa_0=\frac{2\mu(1+\nu)}{R(1-2\nu)} .
\end{equation}
The separation of the elastic sphere by harmonics is due to Lamb~\cite{Lamb1881}, and static solutions are given in~\cite{Lure1964,Sternberg1952,TitovichNorris2012}. The compliance of degree $l$ is $\gamma_l=1/\kappa_l$. Degree zero is a change of volume, which becomes rigid as $\nu\to\tfrac12$, and degree two the change from sphere to ellipsoid. Degree one is a translation of the surface, whose coefficients vanish for a pressure without resultant, and $\gamma_1=0$ is set by convention. The contribution of a single contact to the displacement is evaluated with the same convention and is meaningful after summation over contacts whose forces balance.

\subsection{Six amplitudes with different stiffness}\label{sec:six}
The normal displacements of degrees zero and two have six independent amplitudes, the same number as the deformational degrees of freedom of a homogeneous strain, and the two descriptions produce the same normal displacement, but not the same stiffness. For a homogeneous isochoric strain the stiffness follows from its energy and from the integral of the squared normal displacement as
\begin{equation}\label{eq:affinestiff}
 \kappa_2^{\rm hom}=\frac{5\mu}{R},\qquad \kappa_2=\frac{2\mu}{R}\,\frac{7+5\nu}{7-4\nu},\qquad
 \frac{\kappa_2^{\rm hom}}{\kappa_2}-1=\frac{21-30\nu}{14+10\nu} .
\end{equation}
The excess is 70.6\% at $\nu=0.30$. It arises because a homogeneous strain is associated with a tangential traction on the surface. When this traction is released, the tangential displacement adjusts through the cubic fields $\mathbf u^{\rm K}_{2m}$ at unchanged normal displacement. The number of degrees of freedom is therefore not a measure of quality, and the consequence for the interaction of contacts is examined in Section~\ref{sec:case2}.

\subsection{Removal of the common part}\label{sec:split}
Near a small contact the particle resembles a half-space, whose normal displacement under normal pressure is given by the kernel of Boussinesq~\cite{Boussinesq1885,Johnson1985}
\begin{equation}\label{eq:bous}
 B(\mathbf x,\mathbf y)=\frac{C_{\rm m}}{\pi|\mathbf x-\mathbf y|},\qquad C_{\rm m}=\frac{1-\nu^2}{E} .
\end{equation}
Evaluated with the chord between two points of the sphere, this kernel is likewise diagonal in the spherical harmonics, with eigenvalues
\begin{equation}\label{eq:bl}
 b_l=\frac{2C_{\rm m}R}{l+\tfrac12},\qquad
 \gamma_l=b_l+C_{\rm m}\frac{(1-2\nu)^2}{1-\nu}\,\frac{R}{l^2}+O(l^{-3}) .
\end{equation}
At high degree, where only the neighbourhood of a point matters, the two responses agree, while at low degree the finite size of the particle is felt. This suggests that the exact response be used through degree $L_g$ and the half-space beyond. Accordingly, the compliance is
\begin{equation}\label{eq:csphere}
 C(\mathbf x,\mathbf y)=\underbrace{\frac1{R^2}\sum_{l\le L_g}\gamma_l\sum_mY_l^m(\mathbf x)Y_l^m(\mathbf y)}_{\text{global response}}
 +\underbrace{B(\mathbf x,\mathbf y)}_{\text{local enrichment}}
 -\underbrace{\frac1{R^2}\sum_{l\le L_g}b_l\sum_mY_l^m(\mathbf x)Y_l^m(\mathbf y)}_{\text{common part}} ,
\end{equation}
with the harmonics evaluated in the directions of $\mathbf x$ and $\mathbf y$. The three terms are those of~\eqref{eq:decomp}, and for symmetric loading a related extraction of the singular part was given in~\cite{TitovichNorris2012}. Hence the indentation at a contact, the influence of one contact on another and the displacement of the free surface are described by the same expression. The remaining error is confined to the difference $\gamma_l-b_l$ at degrees above $L_g$, which accounts for the rapid convergence in Fig.~\ref{fig:harmonics}.

\begin{proposition}[Work at given pressure]\label{prop:work}
Let $p$ be a square-integrable normal pressure on the sphere with zero resultant, and let $W_L$ be the elastic energy obtained from~\eqref{eq:csphere} with $L_g=L\ge1$. Then $W_L\le W_{L+1}$, and $W_L$ converges to the exact energy.
\end{proposition}
The increment $W_{L+1}-W_L$ is proportional to $(\gamma_{L+1}-b_{L+1})$ times the squared coefficients of $p$ of degree $L+1$, and comparison of~\eqref{eq:kappa} with~\eqref{eq:bl} shows that $\gamma_l>b_l$ for all $l\ge2$ and $-1<\nu<\tfrac12$. Convergence follows from the decay of $\gamma_l-b_l$ in~\eqref{eq:bl}. The result refers to a given pressure, whereas the forces obtained when the pressure is determined from the contact conditions are not ordered by it.

\subsection{Pressure on a contact}\label{sec:pressure}
Consider a circular patch of radius $a$, small in comparison with $R$, and let $\rho\le1$ and $\theta$ be polar coordinates on the unit disc with $\omega=\sqrt{1-\rho^2}$. The points of the disc may be regarded as the projection of a hemisphere, on which $\omega$ is the height. The projected spherical harmonics~\cite{Hiptmair2018} that are even in $\omega$ are $y_l^m=P_l^m(\omega)\,\mathrm e^{\mathrm im\theta}$ with $l+m$ even, and for the kernel~\eqref{eq:bous} they satisfy~\cite{Boersma1993,Hiptmair2018}
\begin{equation}\label{eq:disc}
 \int_{\rm disc}B\,\frac{y_l^m}{\omega}\,\dd S=C_{\rm m}a\,
 \frac{\Gamma\bigl(\tfrac{l+m+1}2\bigr)\Gamma\bigl(\tfrac{l-m+1}2\bigr)}{\Gamma\bigl(\tfrac{l+m+2}2\bigr)\Gamma\bigl(\tfrac{l-m+2}2\bigr)}\;y_l^m .
\end{equation}
A pressure $y_l^m/\omega$ thus produces a displacement proportional to $y_l^m$. Since pressure and displacement carry different weights,~\eqref{eq:disc} is a weighted eigenvalue problem, whose first member is the pressure below a flat rigid punch.

The individual pressures are singular at the edge of the patch, where the pressure vanishes in smooth contact without adhesion. The functions $y_l^m$ through degree $n+2$ span the polynomials of that degree on the disc, and a polynomial $q$ for which $q/\omega$ vanishes at the edge must contain the factor $1-\rho^2$. Hence
\begin{equation}\label{eq:pressure}
 p=\frac q\omega=\sqrt{1-\rho^2}\;s(\rho,\theta),\qquad\deg s\le n .
\end{equation}
The pressure is therefore a square root multiplied by a polynomial, conveniently expressed in Zernike polynomials~\cite{Bhatia1954}, and the square root is a consequence of the edge condition and not an additional assumption. The constant term is the pressure of Hertz~\cite{Hertz1882}. The linear terms describe a tilt of the pressure caused by neighbouring contacts, and the quadratic ones a change of its profile and an elliptic distortion. For adhesive contact, on the other hand, the singular terms are admitted. For an elliptic patch the pressure space~\eqref{eq:pressure} is retained in the coordinates of the unit disc, although~\eqref{eq:disc} then no longer holds and the integrals are evaluated numerically.

Spherical harmonics thus appear at three levels (Table~\ref{tab:three}). The shape is described by them on the unit sphere, the deformation is generated from them within the particle, and the pressure is expanded in them on a hemisphere.

\begin{table}[htbp]\centering\small
\caption{Spherical harmonics at three levels of the description.}\label{tab:three}
\begin{tabular}{@{}llll@{}}
\toprule
Quantity & Domain & Operator & Functions\\\midrule
Shape & Sphere & Laplace--Beltrami & $Y_l^m$\\
Deformation & Particle & Linear elasticity & Fields~\eqref{eq:trefftz} generated by $r^lY_l^m$\\
Pressure & Disc, as projected hemisphere & Half-space response & $y_l^m/\omega$\\
\bottomrule
\end{tabular}
\end{table}

\subsection{Several contacts}\label{sec:several}
Since the kernel~\eqref{eq:csphere} depends only on the angle between two points, a considerable reduction is possible for large packings. Each contact $c$ is assigned a pressure of Hertz type with resultant $F_c$, and its influence $G_{cj}$ on another contact $j$ of the same sphere, evaluated between the centres of the patches, is a function of the angle between them, tabulated once for each Poisson's ratio. The approach $u_c(F_c)$ of a pair under its own force, including the indentation and the finite size of the spheres, is also tabulated. For given positions, with $\delta_c$ the approach of the undeformed spheres, the forces satisfy
\begin{equation}\label{eq:resultant}
 F_c\ge0,\qquad u_c(F_c)+\sum_{j\ne c}G_{cj}F_j-\delta_c\ge0,\qquad
 F_c\Bigl[u_c(F_c)+\sum_{j\ne c}G_{cj}F_j-\delta_c\Bigr]=0 .
\end{equation}
These are the Signorini conditions at the level of resultants, which do not control the gap at every point. The forces are determined by iteration and applied along the line of centres, and pairs with a small gap are included, because a contact may carry load at negative $\delta_c$ (Section~\ref{sec:prospective}). A contribution from the change of the angles between contacts is omitted from the derivative of the energy with respect to the positions. In a packing of 24 spheres it amounted to about 0.01\% of the mean contact force at $a/R\approx0.08$ and 0.1\% at $a/R\approx0.2$.

\subsection{Response and contact conditions}\label{sec:condition}
The accuracy of a solution depends not only on the response but also on the contact conditions. As an example, a sphere with $R=50$\,mm, $E=70$\,GPa and $\nu=0.33$ is compressed between two rigid platens to a total closure of $1.096$\,mm, for which $a/R\approx0.11$. Three calculations are based on the complete elastic series of the sphere for normal and tangential surface traction. When the gap and the direction of the pressure refer to the original surface normal, the force is 312.6\,kN. When the gap is measured along the normal of the platen, as required by~\eqref{eq:lingap}, it is 317.1\,kN, and when the pressure also acts along that normal, 318.3\,kN. The last force exceeds the first by 1.8\%, mainly because of the gap. Over the range $0.02<a/R<0.16$ the relative difference is nearly proportional to $a/R$, with a factor of about 0.17 at $\nu=0.33$. It increases for smaller $\nu$ but becomes small as $\nu\to\tfrac12$, and it is not reduced by a higher harmonic degree. In the linear calculations below the local part of the displacement is referred to the original normal, and an error of this kind is included.

%% file: 06_grains.tex
\section{Irregular grains and finite strain}\label{sec:grains}
The separation by degree is lost when the particle is not a sphere or when its strain is finite. The two departures are, however, different in nature. Linearity is preserved by a change of shape, so that the response of a grain can still be computed once and reused. At finite strain this is no longer possible, and the global part is therefore represented by a small number of nonlinear degrees of freedom.

\subsection{Irregular grains at small strain}\label{sec:irregular}
On an irregular surface neither the elastic response nor the kernel~\eqref{eq:bous} is diagonal in spherical harmonics, so that a subtraction of harmonics defined on a sphere would remove a wrong displacement. The division into degrees is replaced by one derived from the grain itself.

Let the boundary be represented by points $\mathbf X_q$ with area weights collected in the diagonal matrix $\mathbf W$. The normal components of the global fields form the matrix $\Phi_{q\alpha}=\mathbf N_q\cdot\bs\Psi_\alpha(\mathbf X_q)$, and the global compliance is $\bs\Phi\mathbf A^{-1}\bs\Phi^{\mathsf T}\mathbf W$ with $\mathbf A$ from~\eqref{eq:amatrix}. Its eigenvectors are the patterns of pressure that produce a displacement of the same pattern, and its positive eigenvalues are their compliances, so that they take the place of the spherical harmonics. The retained patterns form the columns of $\mathbf Q_t$, orthonormal in the area product, and their compliances the diagonal matrix $\bs\Lambda$. The normal components of the six rigid displacements, reduced by their projection on $\mathbf Q_t$, with vanishing or dependent columns discarded and the rest made orthonormal, form $\mathbf Q_r$, which corresponds to degree one on the sphere and is excluded from the local response. With $\mathbf Q=[\mathbf Q_t,\mathbf Q_r]$ and
\begin{equation}\label{eq:proj}
 \bs\Pi=\mathbf Q\mathbf Q^{\mathsf T}\mathbf W ,
\end{equation}
the compliance of the grain is approximated by
\begin{equation}\label{eq:csplit}
 \mathbf C_h=\mathbf Q_t\bs\Lambda\mathbf Q_t^{\mathsf T}\mathbf W+(\mathbf I-\bs\Pi)\,\mathbf C_{\rm loc}\,(\mathbf I-\bs\Pi),
\end{equation}
where $\mathbf C_{\rm loc}$ is the action of the half-space kernel. The projection on the right removes the part of the pressure whose effect is contained in the global response, and that on the left the corresponding part of the displacement. If the weights and the retained compliances are positive and $\mathbf W\mathbf C_{\rm loc}$ is symmetric and positive definite on the range of $\mathbf I-\bs\Pi$, then $\mathbf W\mathbf C_h$ is symmetric and positive semidefinite with null space spanned by $\mathbf Q_r$, since its quadratic form is the sum of two non-negative terms. On a sphere, with exact integration, the compliances $\gamma_l$, complete degrees through $L_g$ and degree one assigned to $\mathbf Q_r$, \eqref{eq:csplit} coincides with~\eqref{eq:csphere} after removal of the rigid part.

Symmetry and positivity do not, however, establish the accuracy of the approximation. Equation~\eqref{eq:csplit} is a model of the part that is not retained, in which the half-space replaces the response of the grain and its elastic coupling with the retained patterns is neglected. On a sphere this coupling vanishes, whereas on an irregular grain the result depends to some extent on the number of patterns retained. In the example of Section~\ref{sec:case2}, one interaction stiffness changes by about 13\% when the degree is raised from 10 to 14. The result may also be affected by the traces of rigid displacements on the surface. For the same grain with $\nu=0.20$ and degree 8, 97\% of the squared area-weighted norm of the normal component of one retained pattern lay in the space spanned by the three translations. The stiffness concerned, 830\,kN/m, was then lower by one third than at degrees 6 and 10, where it is about 1250\,kN/m, although the contact forces differed by at most 1.3\%. All results of Section~\ref{sec:case2} were obtained with the selection described here, and a systematic selection of the patterns is the subject of separate work.

In the calculations below a pattern is retained if its compliance is not smaller than
\begin{equation}\label{eq:cutoff}
 \eta_{\min}=\frac{2C_{\rm m}R_{\rm eq}}{L_{\rm eff}+\tfrac12},\qquad L_{\rm eff}=\max\Bigl(2,\,L_g\frac{r_{\min}}{R_{\rm eq}}\Bigr),
\end{equation}
which is the compliance~\eqref{eq:bl} of the shortest wavelength resolved on the part of the surface nearest to the centre, with $R_{\rm eq}$ the radius of the sphere of equal volume and $r_{\min}$ the smallest radius of the grain. At least six and at most $(L_g+1)^2-3$ patterns are kept, which for the grain of Section~\ref{sec:case2} gives 6, 46 and 74 patterns at degrees 2, 8 and 10. Since the half-space kernel does not represent incompressibility, patterns that contain more than 5\% of a uniform pressure, measured by its squared projection in the area product, are retained in addition. On the patches, pressure and displacement refer to the direction of the contact normal, so that loading and observation are adjoint in the retained part.

\subsection{Homogeneous finite strain with a corrected contact law}\label{sec:corrected}
At finite strain no response can be computed in advance. The simplest global description is then the homogeneous deformation $\bs\varphi_i=\mathbf x_i+\mathbf F_i\mathbf Y$, with strain energy $V_{0i}\,\psi(\mathbf F_i)$, and the contact is described by one resultant force, which depends on the approach $d$ of the two deformed surfaces along their common normal. For this purpose, however, the Hertz relation $F=k\,d^{3/2}$ cannot be used without modification, because part of the deformation described by $\mathbf F_i$ is already contained in it. A force $F$ acting on a sphere of radius $R$ causes a displacement $3F/(4\pi ER)$ at its point of application through homogeneous strain. In addition, for a small contact the displacement at its centre differs from that of a half-space under the same pressure by $c^*C_{\rm m}F/R$, where
\begin{equation}\label{eq:cstar}
 c^*=\lim_{a/R\to0}\frac{R}{C_{\rm m}F}\bigl(w_{\rm sphere}-w_{\rm half}\bigr)=\frac{1}{4\pi C_{\rm m}R}\sum_{l=0}^{24}(2l+1)(\gamma_l-b_l),\qquad\gamma_1=0 .
\end{equation}
Here $w_{\rm sphere}$ and $w_{\rm half}$ are the displacements at the centre of the contact under a Hertz pressure of resultant $F$, evaluated with~\eqref{eq:csphere} and with the half-space solution $\tfrac34C_{\rm m}F/a$. The limit is taken at a fixed highest degree, for which the harmonics become constant over the patch, and an evaluation of the difference at $a/R=10^{-3}$ gives the same value. Since a single force is not balanced, $c^*$ is the contribution of one contact to a balanced response, with the convention for degree one of Section~\ref{sec:kappa}. The approach that remains for the local law is therefore
\begin{equation}\label{eq:locallaw}
 d=\Bigl(\frac Fk\Bigr)^{2/3}-c\,F,\qquad
 c=\sum_{i=A,B}\frac{C_{{\rm m},i}}{R_i}\Bigl[\frac{3}{4\pi(1-\nu_i^2)}-c^*_i\Bigr].
\end{equation}
For $\nu=0.45$, $c^*=-0.448$ and the bracket has the value 0.747, which would become 0.734 with terms through degree 200.

The stiffness $k$ follows the deformation. For a homogeneous deformation of a sphere with $\mathbf B=\mathbf F\mathbf F^{\mathsf T}$, the geometric mean of the principal radii of curvature at the point with outward normal $\mathbf n$ is $R_G=RJ/(\mathbf n\cdot\mathbf B\mathbf n)$. The indentation takes place in material that is already deformed and is approximated by an isotropic material with the moduli
\begin{equation}\label{eq:kstiff}
 \mu_s=\tfrac13\mu\,J^{-5/3}\,\mathbf F:\mathbf F,\qquad K_s=\tfrac12K\,(J+J^{-1}),\qquad
 C_s=\frac{3K_s+4\mu_s}{4\mu_s(3K_s+\mu_s)},\qquad
 k=\frac43\,\frac{\sqrt{R_e}}{C_{s,A}+C_{s,B}},
\end{equation}
with $1/R_e=1/R_{G,A}+1/R_{G,B}$, which treats the contact as circular, so that $C_s=C_{\rm m}$ in the original state, and a rigid plane contributes neither curvature nor compliance. For irregular grains the curvature tensors of the two deformed surfaces are added in their common tangent plane, and the elliptic solution of Hertz is used~\cite{Johnson1985}. In $c$, on the other hand, the original radius and moduli are used.

The relation applies for $d>0$, with no force otherwise. For $c>0$ and on the branch that starts at $F=0$, which gives the smaller force, the force at a given approach is larger than that of Hertz, since part of the compliance has been transferred to the global deformation. The branch can be followed only up to $\eta=2/\sqrt{27}\approx0.385$, where $\eta=c\,k\sqrt d$. In order to obtain a law that is defined for larger approach, the inverse on this branch is expanded in powers of $\eta$ to third order, which beyond small $\eta$ is a continuation and not an approximation of~\eqref{eq:locallaw}. The energy of the contact is
\begin{equation}\label{eq:cubic}
 W_c(d,k,c)=k\,d^{5/2}\Bigl(\tfrac25+\tfrac12\eta+\tfrac34\eta^2+\tfrac54\eta^3\Bigr),\qquad
 \frac{\partial W_c}{\partial d}=k\,d^{3/2}\Bigl(1+\tfrac32\eta+\tfrac{21}8\eta^2+5\eta^3\Bigr),
\end{equation}
and that of the assembly
\begin{equation}\label{eq:potential}
 \mathcal E=\sum_iV_{0i}\,\psi(\mathbf F_i)+\sum_cW_c(d,k,c).
\end{equation}
All forces, moments and stresses conjugate to $\mathbf F_i$ are obtained by differentiation, including the derivatives of $k$ with respect to the moduli and curvatures. The second expression in~\eqref{eq:cubic} is thus the force conjugate to the approach at fixed $k$, whereas the resultant obtained by varying the positions of the particles includes the change of $k$ and need not be exactly normal. The force from~\eqref{eq:cubic} is lower than that from~\eqref{eq:locallaw} by 2\% at $\eta=0.20$ and by 10\% at $\eta=0.292$, and the latter value is used below to indicate contacts for which the expansion is no longer accurate.

This construction is an approximate constitutive model, whose global part is valid at finite strain while its local part is a small-strain solution evaluated with current moduli and curvatures. The coefficient $c$ follows from elasticity and is not adjusted to a measured load. It has, however, been derived for a sphere and is applied to irregular grains through the radius of the sphere of equal volume, and it is held constant, so that the slow change of $c^*$ with the size of larger contacts is neglected.

The importance of the correction is apparent from a single sphere compressed between two platens by 10\% of its diameter at $\nu=0.45$ (Table~\ref{tab:subtraction}). The force is underestimated by 14\% with the Hertz model, by 35\% when homogeneous deformation is added without removal of the common part, and by less than 4\% with the correction. In this example the addition of deformation without removal of the common part is therefore worse than its omission.

\begin{table}[htbp]\centering\small
\caption{Force on a neo-Hookean sphere between two platens, $\nu=0.45$. Difference from a finite element solution, in percent. All entries refer to the same finite element mesh.}\label{tab:subtraction}
\begin{tabular}{@{}lrr@{}}
\toprule
Model & 5\% closure & 10\% closure\\\midrule
Hertz & $-9.4$ & $-14.2$\\
Homogeneous deformation, common part not removed & $-27.2$ & $-35.1$\\
Homogeneous deformation, common part removed & $-2.4$ & $-3.6$\\
\bottomrule
\end{tabular}
\end{table}

\subsection{Higher modes at finite strain}\label{sec:highermodes}
A more detailed description is obtained by inserting the fields of Section~\ref{sec:fields} in the energy~\eqref{eq:strainenergy},
\begin{equation}\label{eq:trial}
 \mathbf u_i=\sum_\alpha a_\alpha\bs\Psi_\alpha+\sum_kb_k\mathbf v_k ,
\end{equation}
where $\mathbf v_k$ are interior displacement fields of a half-space under the pressures of Section~\ref{sec:pressure}. The amplitudes are determined by minimisation of the total energy under the Signorini conditions, and the length scale of each local field by an outer minimisation, so that this scale need not coincide with the radius of the region on which the pressure acts. Since global and local fields form one displacement and enter one energy with all their coupling, no part is counted twice, and orthogonalisation serves only to improve the conditioning of the equations. This is the first construction in Table~\ref{tab:meaning}. The fields satisfy the equations of linear elasticity, however, and are therefore only trial functions at finite strain, which limits the accuracy that can be reached by increasing their number. The approach is applied to a single particle in Section~\ref{sec:case1}.

%% file: 07_cases.tex
\section{Three illustrative cases}\label{sec:cases}
Three cases of increasing size illustrate what the framework can represent. The first concerns one particle with one contact and asks how much deformation a few degrees of freedom can describe. In the second, one particle with several contacts is considered, and the question is which degrees of freedom transmit load correctly. The third concerns the difference that deformation makes to an assembly. The cases are intended as illustrations, and a systematic verification is not attempted here.

\subsection{A soft sphere under its own weight}\label{sec:case1}
A sphere of a soft material rests on a smooth rigid plane, on which it settles, flattens at its base and bulges in its lower part. By dimensional analysis, the shape depends only on Poisson's ratio and on the ratio $\rho gR/E$ of weight to stiffness~\cite{Mora2014,Chakrabarti2016}, and for a gel sphere of radius 20\,mm the values considered here correspond to Young's moduli between 10 and 1\,kPa. Settlement denotes the displacement of the top in percent of the original diameter. The neo-Hookean material~\eqref{eq:nh} and the trial fields~\eqref{eq:trial} are used, with axisymmetric fields through degree $L$, the vertical translation and one local field, that of the Hertz pressure, so that there are $2L+1$ degrees of freedom without and $2L+2$ with the local field, not counting the pressure and the length scale of the local field, which is selected by a search for the lowest energy. The translation is assigned to the mass centre after the minimisation, and the condition on the rotation is satisfied by symmetry. Since all coupling between the fields is retained, no part has to be subtracted. The reference is an independent finite element solution with 2401 unknowns, in which the settlement changes by less than 0.05 percentage points on further refinement.

\begin{figure}[!t]\centering
\includegraphics[width=.88\linewidth]{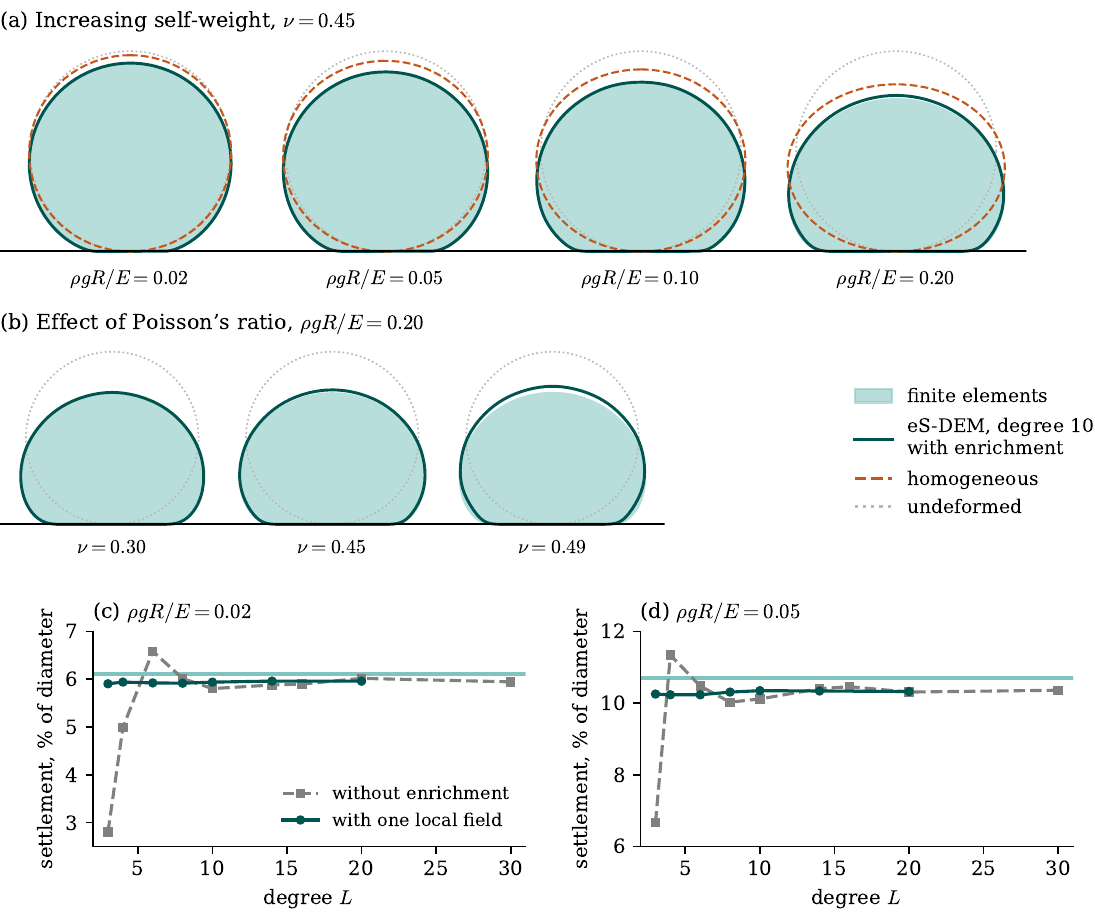}
\caption{Soft sphere under its own weight. (a, b) Deformed shapes. The shaded area is the finite element solution. (c, d) Settlement of the top against the degree of the harmonic fields, with and without one local field, for $\nu=0.45$. The horizontal line is the finite element value. The reference in (a, b) has 2401 unknowns.}\label{fig:case1}
\end{figure}

By the homogeneous deformation the sphere is shortened into an ellipsoid, which touches the plane at a point (Fig.~\ref{fig:case1}a). Although the width is predicted well, a flat base cannot be formed, and the settlement of the top is consequently between one third and 70\% of the reference value. With the harmonic fields and one local field, in contrast, the shape is reproduced over the entire range, and the remaining difference is largest for the heaviest sphere and for $\nu=0.49$ (Fig.~\ref{fig:case1}b).

\begin{table}[!ht]\centering\small
\caption{Settlement in percent of the diameter for $\nu=0.45$, without and with one local field. The numbers of degrees of freedom refer to the calculation without local field.}\label{tab:case1}
\begin{tabular}{@{}rrrrrr@{}}
\toprule
 & & \multicolumn{2}{c}{$\rho gR/E=0.02$} & \multicolumn{2}{c}{$\rho gR/E=0.05$}\\\cmidrule(lr){3-4}\cmidrule(l){5-6}
Degree & Degrees of freedom & Without & With & Without & With\\\midrule
3 & 7 & 2.80 & 5.90 & 6.66 & 10.25\\
6 & 13 & 6.58 & 5.92 & 10.48 & 10.23\\
10 & 21 & 5.80 & 5.94 & 10.11 & 10.35\\
20 & 41 & 6.02 & 5.96 & 10.31 & 10.32\\
30 & 61 & 5.94 & -- & 10.36 & --\\
Finite elements & 2401 & 6.10 & & 10.70 & \\
\bottomrule
\end{tabular}
\end{table}

The effect of the local field is shown in Fig.~\ref{fig:case1}c,d and Table~\ref{tab:case1}. Without it the settlement varies irregularly with the degree, and at $\rho gR/E=0.02$ and degree 3 it is less than half of the reference value. The addition of one local field raises it from 2.80 to 5.90\%, after which it varies by about 1\% between degrees 3 and 20. The value obtained with eight degrees of freedom is thus close to the value of 5.94\% at degree 30 with 61, although no attempt has been made to determine the smallest number of degrees of freedom sufficient for a given accuracy. The benefit also depends on the quantity observed. At degree 10 and $\rho gR/E=0.02$, for instance, the outermost radius at which pressure acts increases from $0.26R$ to $0.32R$, compared with $0.35R$ in the finite element solution.

A difference from the reference remains when the degree is increased, namely 5.96 against 6.10\% at $\rho gR/E=0.02$ and about 22.1 against 23.4\% at $0.20$. Since nearly the same value is approached with and without the local field, the remaining difference appears to be due mainly to the fields, which satisfy the equations of linear elasticity and not those at finite strain (Section~\ref{sec:highermodes}), although an influence of the contact cannot be excluded. These contacts are, moreover, not small, and the advantage of the enrichment for small contacts is that shown in Fig.~\ref{fig:harmonics}.

\subsection{An irregular grain between several platens}\label{sec:case2}
The second case concerns a linear elastic grain with $E=70$\,GPa and $\nu=0.33$, whose radius is $r_0=50\,\text{mm}+\sum s_{lm}Y_l^m$ with $(s_{20},s_{22},s_{30},s_{32})=(10,7,5,4)$\,mm. Three pairs of rigid platens act along the normalised directions $(1,0,0)$, $(0.2,1,0)$ and $(0.2,0.1,1)$, and each platen advances by 75\,$\mu$m. The pressure on each patch is the square root $\sqrt{1-\rho^2}$ multiplied by a quadratic polynomial. The grain is free to translate, but its rotation is prevented. The mean force of a pair is denoted by $F_i$ and its closure by $D_i$, which is initially 150\,$\mu$m. Since the three directions are independent, the interaction stiffness $K_{ij}=\partial F_i/\partial D_j$ with $i\ne j$ vanishes in the absence of elastic interaction. The reference is a boundary element (BEM) solution~\cite{Brebbia1984} on a graded curved surface mesh with 5105 vertices and piecewise linear displacements, in which the unilateral conditions are enforced by an active-set method with the same restraints as in the present model. Both solutions are differentiated by central differences with increments of 4\,$\mu$m in the closure of a pair. The symmetric part $\tfrac12(K_{ij}+K_{ji})$ is reported, so that reciprocity is not tested by these values.

\begin{figure}[htbp]\centering
\includegraphics[width=.98\linewidth]{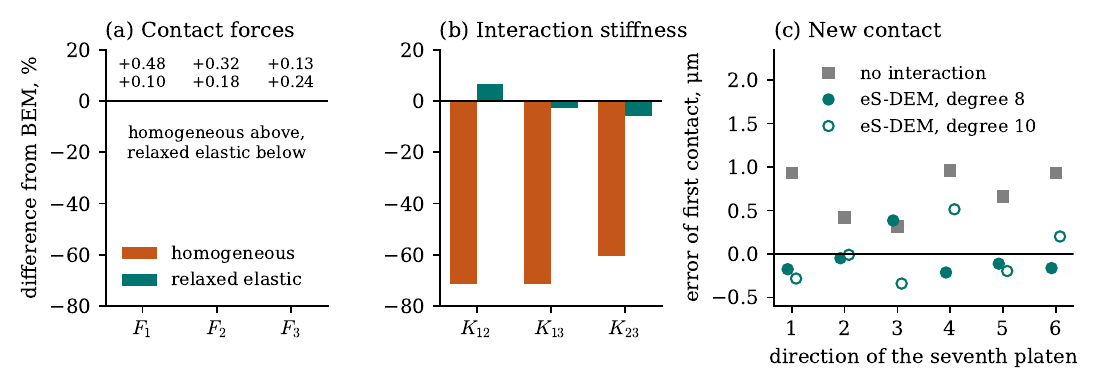}
\caption{Irregular grain between platens. (a, b) Six homogeneous and six relaxed elastic modes, compared with the boundary element solution. (c) Position of a seventh platen at first contact, for six directions. The ordinate is the position in the model minus that in the boundary element solution, and positive values denote late contact. The calculations in (c) use degrees 8 and 10 and a different reference mesh.}\label{fig:case2}
\end{figure}

\paragraph{Six modes of different origin.} Two global spaces of equal dimension are compared with an identical local representation. The first contains the six homogeneous strains, and the second the six patterns obtained from the 19 fields through degree two (Section~\ref{sec:irregular}). In each case the mean forces differ from the reference by less than 0.5\% (Fig.~\ref{fig:case2}a). The interaction stiffness, however, does not. It is underestimated by 60 to 72\% with the homogeneous strains, whereas it is reproduced to within 7\% by the relaxed modes (Fig.~\ref{fig:case2}b and Table~\ref{tab:case2}).

\begin{table}[htbp]\centering\small
\caption{Interaction stiffness per pair closure, in kN/m, with the difference from the boundary element solution.}\label{tab:case2}
\begin{tabular}{@{}lrrr@{}}
\toprule
 & $K_{12}$ & $K_{13}$ & $K_{23}$\\\midrule
Boundary elements & 2031.9 & 2316.7 & 2177.1\\
Six homogeneous modes & 584.1 ($-71.3\%$) & 660.4 ($-71.5\%$) & 860.4 ($-60.5\%$)\\
Six relaxed elastic modes & 2170.4 ($+6.8\%$) & 2256.6 ($-2.6\%$) & 2051.5 ($-5.8\%$)\\
\bottomrule
\end{tabular}
\end{table}

The result is consistent with the analysis of Section~\ref{sec:six}, although on the grain the retained patterns and the projected local response change at the same time. A homogeneous strain requires a tangential traction that is not present, so that the particle appears too stiff in its change of shape. The force at an existing contact is governed mainly by the local indentation and is thus insensitive to this error, whereas the interaction is transmitted by the change of shape. Two models with the same number of degrees of freedom may consequently agree in the forces and differ in the property for which these were introduced.

The comparison was repeated for a sphere, for a second grain with $(s_{20},s_{21},s_{22},s_{31},s_{3,-2})=(-12,6,5,4,4)$\,mm and for other values of Poisson's ratio, with solutions of higher degree as reference. In all cases both sets of modes gave the mean forces to within 1.3\%. With the homogeneous modes the interaction was underestimated by at least 30\%, and at $\nu=0.20$ even the wrong sign was predicted. The relaxed modes were within about 5\% for the sphere and 15\% for the first grain, where at $\nu=0.45$ the exception for uniform pressure of Section~\ref{sec:irregular} adds a seventh pattern. One stiffness of the second grain, however, was 30\% too low. Six modes are therefore not sufficient in general, although their origin remains decisive.

\paragraph{A new contact.} In a separate calculation with global fields through degrees 8 and 10, a seventh platen approaches the grain while the six others are held. Its direction is, in the order of Fig.~\ref{fig:case2}c, $(-1,1,1)$, $(1,-1,1)$, $(1,1,-1)$, $(-1,-1,1)$, $(-1,1,-1)$ and $(1,-1,-1)$, each divided by $\sqrt3$. The position at first contact is evaluated from~\eqref{eq:onset} at the point where the approaching plane is tangent to the original surface, which is accurate to first order in the displacement if the point is an isolated minimum of $h$ with non-vanishing curvature. The result is compared with a boundary element solution on a mesh with 4715 vertices, interpolated at the same point. The largest error in the six directions is 0.39\,$\mu$m at degree 8 and 0.51\,$\mu$m at degree 10. If the interaction of the contacts is suppressed, contact is late in every direction, by up to 0.96\,$\mu$m, although in the third direction the calculation without interaction is the closest. The displacement responsible for these differences is of the order of 1\,$\mu$m and thus about 1\% of the advance of the platens. It is nevertheless sufficient to decide whether a contact exists.

\subsection{\texorpdfstring{Packings of 10\,000 particles}{Packings of 10,000 particles}}\label{sec:case3}
In the third case $10\,000$ particles are compressed in a rectangular box with smooth walls. The material has $E=2$\,MPa and $\nu=0.45$. Three shapes are considered, namely spheres, nearly round grains and elongated grains. The nearly round grains are generated from ten shapes of degree three, for which the ratio of the largest to the smallest width is between 1.08 and 1.13, and the elongated grains from ten convex shapes of degree four, obtained from ellipsoids with a small asymmetry, for which this ratio is between 1.41 and 1.52. The individual volumes are the same for the three shapes. Each packing is first compressed isotropically to a nominal solid fraction of 0.64, defined by the original volume of the particles, and then uniaxially with fixed lateral walls, so that the solid fraction is 0.80 at an axial strain of 20\%. Contact is frictionless, and the particles are relaxed after each increment of strain by the fast inertial relaxation engine~\cite{Bitzek2006}, in which the inertia is fictitious.

Three models are applied to the spheres. The first is that of Hertz. The second is linear, with the response~\eqref{eq:csphere} through degree 24 in the form~\eqref{eq:resultant}, and is used up to an axial strain of 10\%. The third combines homogeneous finite strain with the corrected contact law of Section~\ref{sec:corrected}. The first and the third are also applied to the grains. The Hertz calculations use the same program with the deformation of the particles suppressed and $c=0$, so that conventional DEM is recovered as a member of the framework. Results are given for the states in which the axial stress exceeds 0.5\,kPa in both models, namely from 5\% strain for the spheres and the nearly round grains and from 12\% for the elongated ones. In each of these states the root mean square of the unbalanced forces, moments and, at finite strain, residuals conjugate to $\mathbf F_i$ is below $10^{-3}$ of the mean contact force, or of its product with the mean original radius. The axial stress is $\sigma_{zz}=V^{-1}\sum_cf_{c,z}\,\ell_{c,z}$, with the current volume $V$ of the box, the contact force $\mathbf f_c$ and the vector $\bs\ell_c$ between the centres, positive in compression. At a wall $\bs\ell_c$ extends from the centre of the particle to the plane of the wall.

\begin{figure}[htbp]\centering
\includegraphics[width=\linewidth]{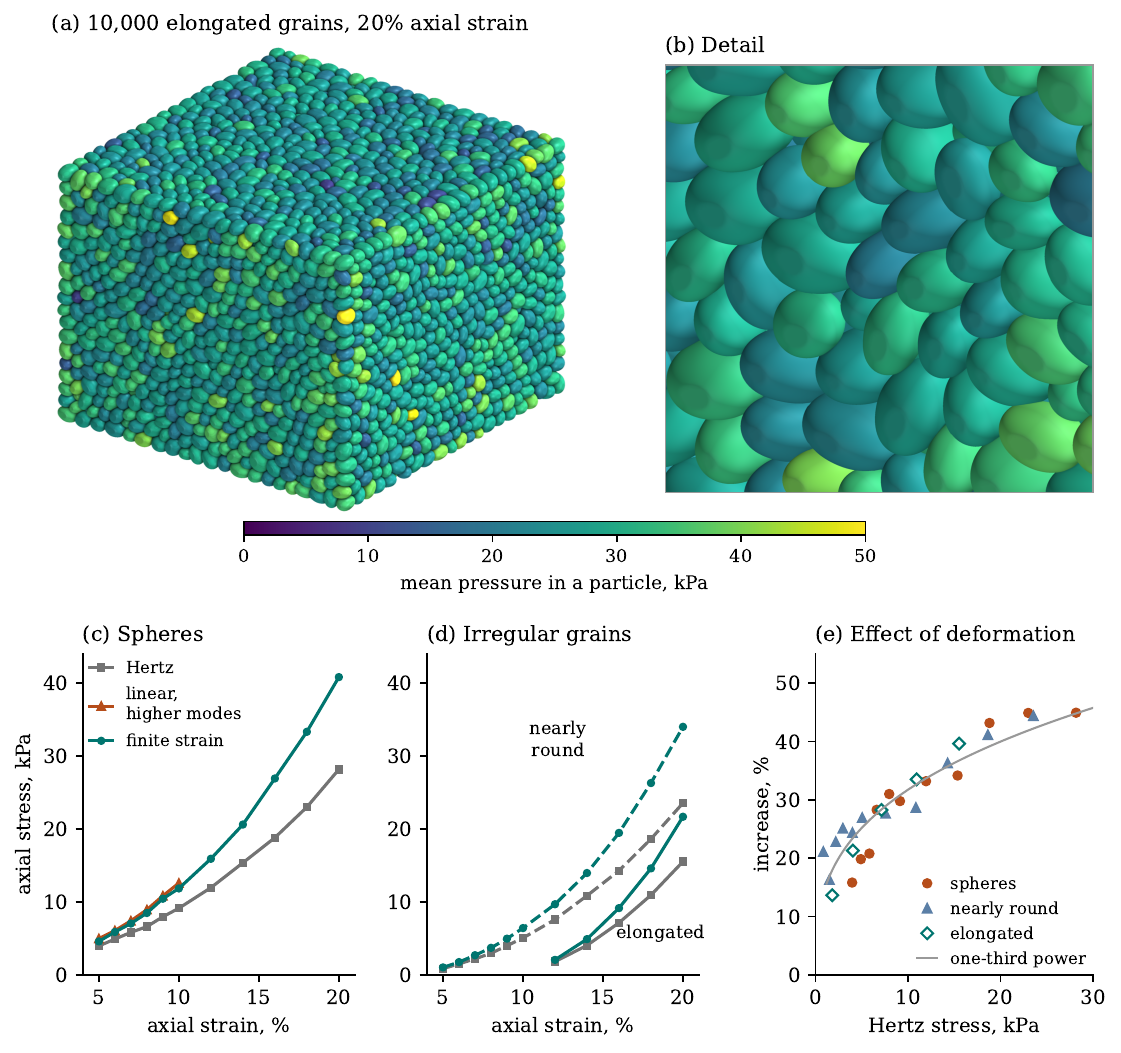}
\caption{Packings of $10\,000$ particles. (a) Elongated grains at 20\% axial strain. (b) Detail. The darker discs are flat faces in contact with the walls. (c, d) Axial stress. (e) Increase of the axial stress due to deformation, at finite strain, against the stress of the Hertz model at the same axial strain. Parts of particles that overlap in the calculation are drawn flat in (a) and (b).}\label{fig:case3}
\end{figure}

\begin{table}[htbp]\centering\small
\caption{Axial virial stress in kPa for the Hertz model (H), the linear model of degree 24 (L) and finite strain (F), with the increase over the Hertz model.}\label{tab:case3}
\setlength{\tabcolsep}{4.5pt}\begin{tabular}{@{}rrrrrrrr@{}}
\toprule
 & \multicolumn{3}{c}{Spheres} & \multicolumn{2}{c}{Nearly round grains} & \multicolumn{2}{c}{Elongated grains}\\\cmidrule(lr){2-4}\cmidrule(lr){5-6}\cmidrule(l){7-8}
Strain & H & L & F & H & F & H & F\\\midrule
5\% & 3.96 & 4.97 (26\%) & 4.59 (16\%) & 0.84 & 1.02 (21\%) & -- & --\\
10\% & 9.13 & 12.58 (38\%) & 11.85 (30\%) & 5.05 & 6.41 (27\%) & -- & --\\
14\% & 15.36 & -- & 20.61 (34\%) & 10.85 & 13.96 (29\%) & 4.04 & 4.90 (21\%)\\
20\% & 28.17 & -- & 40.83 (45\%) & 23.55 & 34.01 (44\%) & 15.52 & 21.68 (40\%)\\
\bottomrule
\end{tabular}
\end{table}

The stress is influenced markedly by the shape of the particles (Fig.~\ref{fig:case3}c,d and Table~\ref{tab:case3}). At 20\% strain little more than half of the stress of the spheres is carried by the elongated grains. A plausible reason is that ellipsoids can be packed randomly at a higher density than spheres~\cite{Donev2004}, and in the present calculation a load-bearing network appears only at a solid fraction between 0.71 and 0.73. For every shape the stress is raised by the deformation of the particles, and increasingly so with compression. For the spheres, moreover, the two deformable models lie close to each other: between 5 and 10\% strain the stress at finite strain is 3 to 8\% below that of the linear model, although one retains higher modes at small strain and the other a homogeneous deformation at finite strain. As a measure of sensitivity, the Hertz model was also solved with the program of the linear calculations, and the two results differ by up to 2.3\%, because small differences lead to different rearrangements.

In Fig.~\ref{fig:case3}e the relative difference in axial stress between the two models at the same axial strain is plotted against the axial stress $\sigma_{\rm H}$ of the Hertz model at that strain. In this representation the three loading paths follow a similar trend, and at Hertz stresses above 7\,kPa they agree to within about five percentage points. A dependence of this kind can be made plausible by the two length scales of Section~\ref{sec:intro}. For a fixed contact network the axial stress of the Hertz model can be written as
\begin{equation}\label{eq:meanstress}
 \sigma_{\rm H}=\mathcal A\,\frac{\bar F}{R^2},
\end{equation}
where $\bar F$ is the mean contact force and the dimensionless factor $\mathcal A$ contains the influence of density, coordination, fabric, shape and the correlation of forces with orientation. The ratio of the displacement remote from a contact to the indentation is of order $a/R$, and for contacts of Hertz type $a/R$ increases with the cube root of $\bar F/(ER^2)$. Since a small relative change of the approach leads to a relative change of the force of the same order, it follows, if $\mathcal A$ and the network change little, that the stress $\sigma_{\rm F}$ at finite strain satisfies
\begin{equation}\label{eq:third}
 \frac{\sigma_{\rm F}}{\sigma_{\rm H}}-1\ \propto\ \Bigl(\frac{\sigma_{\rm H}}{E}\Bigr)^{1/3} .
\end{equation}
This is a scaling hypothesis and not a constitutive result. A regression of the logarithms of the 26 states with $\sigma_{\rm H}>1.5$\,kPa gives the exponent $0.38$ with a standard error of $0.03$, and with the exponent fixed at one third the scatter is about three percentage points. The standard error does not represent the variation between packings, since successive states of a loading path are not independent and only one path is available for each shape. For these gravity-free packings under a prescribed history of strain, a common change of $E$ leaves the dimensionless equilibrium equations unchanged, so that a different modulus would lead to the same curves. The influence of Poisson's ratio and of the packing, however, remains to be examined. If the hypothesis is confirmed for other values of Poisson's ratio and other packings, the level of stress relative to the modulus would indicate when the deformation of the particles has to be considered.

Three qualifications are necessary. First, the comparison is between models and does not constitute a validation, since no reference solution exists at this scale. Secondly, only one packing has been prepared for each shape, and the stress includes the effect of contact networks that have developed independently. Finally, the corrected contact law approaches the limit of its derivation in dense packings. At 20\% strain, contacts with $\eta\ge0.292$ carry 19\% of the normal force in the packing of spheres, 9\% in that of the nearly round grains and 3\% in that of the elongated ones, and four contacts in all exceed $2/\sqrt{27}$. In the linear calculation the tabulated self-displacement extends to $a/R\approx0.3$, beyond which its coefficient is held constant, and at 10\% strain contacts above this limit carry 4\% of the force. These figures indicate the reliance on the approximation and are not estimates of an error.

The time is increased considerably by the deformation, but the memory only slightly. On a laptop graphics processor (NVIDIA RTX 4060), for example, single runs of the spheres between 5 and 20\% strain took 0.38\,min with the Hertz model and 5.7\,min at finite strain, and those of the nearly round grains 4.2 and 80.8\,min, while none of these calculations required more than about 150\,MiB.

%% file: 08_scope.tex
\section{Scope and extensions}\label{sec:extend}
The formulation has been developed for elastic particles with smooth surfaces in frictionless contact, the examples are quasi-static, and the contact patches are separate and approximately elliptical. Within the framework, however, each of these restrictions has a definite place, and the principal changes caused by its removal can be stated (Table~\ref{tab:extensions}).

\begin{table}[htbp]\centering\small
\caption{Extensions, the part of the framework that they affect and the parts that are retained.}\label{tab:extensions}
\begin{tabularx}{\linewidth}{@{}>{\raggedright\arraybackslash}p{.30\linewidth}>{\raggedright\arraybackslash}X>{\raggedright\arraybackslash}X@{}}
\toprule
Extension & Principal changes & What is retained\\\midrule
Friction and adhesion & Interface law (Section~\ref{sec:interface}), tangential response, edge conditions & Normal response of the particle\\
Plasticity, viscosity, damage & Material law, with history in the particle (Section~\ref{sec:material}) & Contact conditions\\
Rapid impact and waves & Inertia of the deformation (Section~\ref{sec:reduce}), impact law & Shape and impenetrability\\
Edges, large or merging patches & Local solution (Section~\ref{sec:pressure}) & Global response\\
Hollow or not star-shaped particles & Representation of shape (Section~\ref{sec:shape}) & Governing equations\\
\bottomrule
\end{tabularx}
\end{table}

Friction is the most immediate extension. The governing equations and the elastic fields already include tangential motion, and the local response to a tangential traction on a half-space is known from Cerruti~\cite{Cerruti1882,Johnson1985}, although it is coupled with the normal response unless $\nu=\tfrac12$. The common part has then to be derived for three components of traction instead of one, and a second unknown region, by which stick is separated from slip, has to be introduced. In the solution of Cattaneo and Mindlin~\cite{Cattaneo1938,Mindlin1949} the tangential traction is the difference of two distributions of Hertz type, so that the functions of Section~\ref{sec:pressure} on two concentric discs may be sufficient. The changes of principle are those of Section~\ref{sec:twocases}, namely the loss of a potential and the dependence on the loading path. For adhesion, on the other hand, the singular terms in~\eqref{eq:disc} are admitted, and the pressure in the theory of Johnson, Kendall and Roberts~\cite{JKR1971} is indeed the sum of the Hertz term and the first of them.

For inelastic materials the global fields remain available as trial functions, whereas the local solution for an elastic half-space ceases to be valid when plastic flow is not confined to the neighbourhood of a contact. In dense compaction the patches also become large and may merge, and the first case indicates that global degree and local enrichment then have to be balanced. Applications are envisaged in the compaction of powders, the calendering of electrodes and the packing of soft particles, where the contact area, the remaining pore space and the recovery on unloading depend on the deformation of the free surface.

\section{Conclusions}\label{sec:conclude}
A variational framework for deformable particle systems has been established as an extension of the discrete element method. Since the deformation of a particle in an assembly involves the scales of the particle and of the contact, it is represented as the sum of a global response and a local enrichment, from which their common part is removed. The representations of shape, deformation and contact have been classified by a small number of independent questions, and existing methods, including conventional DEM, appear as particular combinations of the answers. In the realisation developed here, termed eS-DEM, the shape is described, the deformation generated and, on a hemisphere, the contact pressure expanded by means of spherical harmonics. In a benchmark with prescribed pressure, the enrichment kept the required harmonic degree low and nearly independent of the contact size.

The meaning of the common part depends on the construction. If global and local fields enter one energy as one displacement, no special treatment is required. If separately evaluated linear responses are added, on the other hand, the common part is defined by the energy projection and must be removed from both the pressure and the displacement, which is exact by degree on a sphere and approximate on an irregular grain. At finite strain it takes the form of a correction to the contact law, and in the example considered the addition of a homogeneous deformation without this correction gave a larger error than the omission of deformation altogether.

The three cases lead to the following conclusions. For a soft sphere under its own weight, one local field added to an approximation of degree three raised the settlement from less than half of the reference value to within 4\% of it. The origin of the deformation modes was found to be as important as their number, since two sets of six modes each gave the contact forces to within 0.5\% but very different interaction between the contacts. In packings of $10\,000$ particles the deformation raised the axial stress at 20\% compression by 40 to 45\% above that of the Hertz model. When plotted against the stress of the Hertz model at the same strain, the relative increase followed a similar trend for the three shapes, whose approximate cube-root dependence is consistent with a contact-scale estimate but remains a hypothesis to be tested for other values of Poisson's ratio and other packings.

The question posed at the outset can therefore be answered in part. A dense assembly is governed by the deformation of its individual particles through the interaction of their contacts and through the contacts that are thereby created. Both can be represented at the scale of an assembly by a small number of degrees of freedom per particle, provided that these are chosen for their mechanical quality and that no part of the deformation is counted twice. The extension to friction and to inelastic materials, and the validation against experiments on dense packings, nevertheless remain to be carried out.

\vspace{6pt}\noindent\textbf{Declaration of Generative AI Use.} Generative AI assistants were used as supporting tools during manuscript preparation. Their roles included checking mathematical derivations and algebraic steps; identifying possible logical gaps, redundancies and repetition; assisting with language polishing; and checking consistency of terminology, notation, equations and cross-references. They were used as assistants rather than as sources of scientific authority. All mathematical arguments, scientific interpretations, technical decisions and final text were reviewed and determined by me.

%% file: 09_benchmark.tex
\section{A benchmark for the resolution of contact deformation}\label{app:benchmark}
The problem of Fig.~\ref{fig:harmonics} has an analytical solution and contains both length scales of a contact, so that other representations of deformation can be tested against it.

\paragraph{Problem and solution.} A homogeneous linear elastic sphere of radius $R$, with Young's modulus $E$ and Poisson's ratio $\nu$, carries the normal pressure
\begin{equation}\label{eq:benchpressure}
 p(\vartheta)=p_0\sqrt{1-\Bigl(\frac{R\sin\vartheta}{a}\Bigr)^2}\quad\text{for}\quad R\sin\vartheta\le a
\end{equation}
on two opposite caps, where $\vartheta$ is the angle from the nearer pole. The remainder of the surface is free, and the tangential traction is zero everywhere. The axial resultant on each cap is $F=\tfrac23\pi p_0a^2$. Although the pressure is that of the Hertz theory, it is prescribed, so that no contact problem has to be solved, and the inward normal displacement $w(\vartheta)$ is required on the entire surface. With the Legendre coefficients $p_l$ of the pressure, which are evaluated accurately by Gauss quadrature after the substitution $R\sin\vartheta=a\sin\phi$, and the compliances $\gamma_l=1/\kappa_l$ of~\eqref{eq:kappa},
\begin{equation}\label{eq:benchsolution}
 w(\vartheta)=\sum_{l=0,2,\dots}\gamma_l\,p_l\,P_l(\cos\vartheta).
\end{equation}
The series~\cite{Lamb1881,Lure1964,Sternberg1952} converges slowly, which is the subject of the test, and reference values are better computed from
\begin{equation}\label{eq:benchfast}
 w(\mathbf x)=\int_\Gamma\frac{C_{\rm m}}{\pi|\mathbf x-\mathbf y|}\,p(\mathbf y)\,\dd S
 +\sum_{l=0,2,\dots}(\gamma_l-b_l)\,p_l\,P_l(\cos\vartheta),
\end{equation}
with $b_l$ from~\eqref{eq:bl}. The concentrated part is then contained in the integral, which is evaluated directly, and the terms of the series decrease more rapidly. If the series in~\eqref{eq:benchfast} is truncated at degree $L$, the enriched solution of that degree is obtained.

\paragraph{Reference values and measures of error.} The displacement at two points is listed in Table~\ref{tab:benchvalues}. The values were computed from~\eqref{eq:benchfast}, are unchanged in all digits when the number of terms is doubled, and agree to $10^{-7}$ with direct summation of~\eqref{eq:benchsolution}. An axisymmetric finite element solution with $18\,624$ unknowns gave $0.139674$ and $-0.0033812$ for $a/R=0.10$ and $\nu=0.30$. Two measures of error are proposed, namely the largest error of $w$ on the surface divided by its value at the pole, by which the resolution of the contact is tested, and the relative error at the equator, by which the displacement of a free surface is tested. The degree from which each remains below 1\% is given in Table~\ref{tab:benchdegree}. A result should be accepted only if it persists at higher degree, since the error does not decrease monotonically.

\begin{table}[htbp]\centering\small
\caption{Reference values of the inward displacement at the pole and at the equator, in units of $p_0R/E$. Negative values denote outward displacement.}\label{tab:benchvalues}
\begin{tabular}{@{}rrrrr@{}}
\toprule
 & \multicolumn{2}{c}{$\nu=0.30$} & \multicolumn{2}{c}{$\nu=0.45$}\\\cmidrule(lr){2-3}\cmidrule(l){4-5}
$a/R$ & Pole & Equator & Pole & Equator\\\midrule
0.10 & 0.1396709 & $-0.0033809$ & 0.1217695 & $-0.0040994$\\
0.05 & 0.0707681 & $-0.0008462$ & 0.0617818 & $-0.0010256$\\
0.02 & 0.0285006 & $-0.0001354$ & 0.0249204 & $-0.0001641$\\
\bottomrule
\end{tabular}
\end{table}

\begin{table}[htbp]\centering\small
\caption{Degree from which the error remains below 1\% for $\nu=0.30$ in all even degrees tested up to 998, with the number $(L+1)^2$ of harmonics in brackets.}\label{tab:benchdegree}
\begin{tabular}{@{}rrrrr@{}}
\toprule
 & \multicolumn{2}{c}{Surface} & \multicolumn{2}{c}{Equator}\\\cmidrule(lr){2-3}\cmidrule(l){4-5}
$a/R$ & Harmonics only & Enriched & Harmonics only & Enriched\\\midrule
0.10 & 112 ($12\,769$) & 4 (25) & 66 ($4\,489$) & 6 (49)\\
0.05 & 224 ($50\,625$) & 2 (9) & 124 ($15\,625$) & 8 (81)\\
0.02 & 558 ($312\,481$) & 0 (1) & 196 ($38\,809$) & 8 (81)\\
\bottomrule
\end{tabular}
\end{table}